\documentclass[12pt]{article}
\usepackage{amssymb}
\usepackage{amsmath}
\usepackage{graphicx}
\usepackage{nicefrac}
\usepackage{xcolor}
\usepackage{subcaption}
\usepackage[colorlinks=true,linkcolor=blue,citecolor=blue,urlcolor=blue]{hyperref}

\title{Dynamical Dark Energy Model Inspired by the Holographic Braneworld Scenario}
\author{
	Neven Bili\'c\thanks{bilic@irb.hr}
	\\
	{\it Division of Theoretical Physics, Rudjer Bo\v{s}kovi\'{c} Institute,}
	\\ {\it Zagreb 10000, Croatia}
	\vspace{0.1in}
	\and
	Dragoljub D.\ Dimitrijevi\'{c}\thanks{ddrag@pmf.ni.ac.rs},
	Goran S.\ Djordjevic\thanks{gorandj@junis.ni.ac.rs}, Milan Milo\v{s}evi\'{c}\thanks{milan.milosevic@pmf.edu.rs}
	\\
	{\it Department of Physics,
		University of Ni\v{s}, Ni\v{s} 18000,  Serbia}
	\vspace{0.1in}
	\and
	Marko Stojanovi\'{c}\thanks{marko.stojanovic@pmf.edu.rs}
	\\
	{\it Faculty of Medicine, University of Ni\v{s}, Ni\v{s} 18000, Serbia}
}

\begin{document}
	\maketitle
	\flushbottom

	\thispagestyle{empty}

	\vspace{0.3cm}

	\abstract{
		We investigate the late-time acceleration in the holography-inspired cosmology with tachyon matter. This model leads to observable deviations from the standard $\Lambda$CDM cosmology at late periods of the Universe's evolution. The model does not predict a transition of the recent Universe from a phantom regime.
	}

	\section{Introduction}
	The discovery of accelerated Hubble expansion by two groups, the Supernova  Cosmology Project led by  Perlmutter \cite{perl1} and the High-Z Supernova Search Team led by Riess and   Schmidt
	\cite{ries1},
	has presented physics with a profound challenge: to account
	for a critical Universe in which about 70\% is in the form of
		{\em dark energy} with an equation of state
	$w_{\rm DE}\equiv p_{\rm DE}/\rho_{\rm DE} \simeq - 1$.
	Aside from the obvious cosmological constant $\Lambda$, a variety of
	models based on {\em quintessence}
	\cite{wett2}
	and  {\em k-essence}
	\cite{arme3}
	have been put forward (for reviews, see, e.g.,
	\cite{peeb4}).
	One characteristic of the aforementioned models is the
	assumption that dark energy (DE) is separate and distinct from
	dark matter (DM), which comprises 25\% of the Universe with
	$w_{\rm DM} = 0$, the remaining 5\% being ordinary baryonic
	matter.
	Recent observational evidence seems to support the idea, originally suggested in quintessence models, that DE may be evolving with time \cite{desi,Wu:2025wyk,Wolf:2025jed}. If so, the Universe's evolution deviates from the standard $\Lambda$CDM model, and hopefully
this property may resolve the Hubble tension.
	Here we study a dark-energy model inspired by the cosmology in the holographic braneworld.

	In a braneworld  scenario, matter is confined
	on a brane moving in the higher-dimensional bulk,
	with only gravity allowed to propagate in the bulk  \cite{arkani}.
	If the brane is located at the boundary of
	a 5-dimensional asymptotically AdS space-time,
	we refer to this type of braneworld as the holographic braneworld.
	It has been shown  \cite{apostolopoulos,bilic1,bertini1} that the modification of Einstein equations
	on the holographic brane is substantial and yields a modified background cosmology
	with a quartic term $\propto \ell^2H^4$ in Friedmann equations, where $\ell$ is the curvature radius of the AdS$_5$ bulk
	and $H$ is the Hubble expansion rate.
	Newton's law tests constrain the value of $\ell$
	since the extra-dimension  effects
	strengthen Newton's gravitational field; tabletop tests of Newton's laws \cite{long}
	yield a limit on the AdS$_5$
	curvature,  $\ell < 0.1$ mm \cite{bilic1}.
	With this value of  $\ell$, the background cosmology today is practically unaffected by the quartic modification.

	A similar background cosmology appears in a special class of the so-called modified Gauss-Bonnet (MGB) gravity models. 
	The gravitational action
	in MGB gravity is a general function of two variables: the Ricci scalar $R$ and the Gauss-Bonnet invariant $\mathcal{G}$.
	The functional dependence on $R$ and $\mathcal{G}$ can be further constrained by physical requirements.
	If one
	requires that the second Friedmann equation is linear
	in $\dot{H}$, one finds that,
	in addition to the Einstein-Hilbert term, the gravitational Lagrangian can contain
	a function of $R$ and $\mathcal{G}$ of the form
	$f(J)$ depending only on one invariant \cite{gao}
	\begin{equation}
		J^2= \frac{1}{12}
		\left(-R+\sqrt{R^2-6\mathcal{G}}
		\right)
		\label{eq1003}
	\end{equation}
	normalized so that $J^2=H^2$ for a spatially flat cosmology at background level.
	In this case, the first Friedmann equation takes the form
	\begin{equation}
		H^2+\frac16 \left( f(H) - H\frac{\partial f}{\partial H}\right)
		=\frac{8\pi G }{3}\rho .
		\label{eq1006}
	\end{equation}
	where $f(H)$ is a general function of $H$.
	In particular, the choice $f(J)=\ell^2 J^4/2$,
	where  $\ell$ is a coupling constant with dimension of length,
	yields the Friedmann equation precisely of the form obtained in the
	spatially flat holographic
	cosmology \cite{gao,bertini2}. In this case, the length scale $\ell$ is not constrained by the above-mentioned
	Newton's law tests but only constrained by recent cosmology. In our numerical computation, its value will be taken to lie in the range of order $(10^{-4}\div 0.3) H_0^{-1}$, where $H_0^{-1}$ is the Hubble horizon radius today.
	With this,
	the quartic term will be small but nonnegligible compared to $H^2$. This scenario, based on MGB gravity with a specially chosen Lagrangian that closely mimics the cosmology on the holographic brane, is actually inspired by the holographic braneworld. For that reason, in the following, our model will be referred to
	as the {\em holographic braneworld cosmology}.
	
Note that our model should not be confused with
	the braneworld DE model proposed recently by Mishra et al \cite{mishra}. In this model, based on the DGP braneworld scenario \cite{dvali}, the 3+1 brane is embedded in an infinite 4+1 dimensional Minkowski space. In contrast to our model, the scale $\ell$ that appears in the modified Friedmann equation in Ref. \cite{mishra} is larger than the Hubble radius, roughly of the order of ten Hubble radii.

	To show
	how the modification of Friedmann-Robertson-Walker (FRW) cosmology, motivated by the holographic braneworld scenario, affects dynamical DE,
	is our main motivation.
	Following the approach of Ref.\ \cite{bilicJCAP}, we investigate the late-time acceleration in the holographic braneworld cosmology with tachyon DE in addition to cold DM. We assume
	the FRW  metric with nonvanishing spatial curvature quantified by the so-called {\em curvature density parameter} $\Omega_k$.
	Although the Universe appears nearly flat, i.e., with $\Omega_k\simeq 0$,
	recent observational data suggest that the Universe may be closed \cite{buchert,divalentino,chudaykin,handley}, i.e., with a small         
        negative $\Omega_k$ of order $\Omega_k\simeq -0.01$.
	Besides, a recent theoretical analysis has led to a no-go theorem \cite{burwig,khlopov}, disfavoring open Universes, i.e., those with
	$\Omega_k\geq 0$.

	The tachyon models,  extensively studied in the context of DE
	\cite{bilic4,bilic5,bagla,singh1,singh2},
	are of particular interest as in these models DE is described
	by the tachyon field originating in string theory.
	The existence of tachyons in the perturbative spectrum of string theory
	indicates that the perturbative vacuum is unstable and that there exists a true vacuum
	towards which a tachyon field $\theta$ tends \cite{gibbons}.
	The basics
	of this process are represented by an effective field theory model \cite{sen},
	dubbed the {\rm tachyon condensate},
	with a Lagrangian of the Dirac-Born-Infeld (DBI) form
	\begin{equation}
		{\cal{L}} = - V(\theta)
		\sqrt{1-g^{\mu\nu}\theta_{,\mu}\theta_{,\nu}}  ,
		\label{eq0000}
	\end{equation}
	where  $\theta$ is a scalar field of dimension of length
	and
	the dimensionless potential $V$ is a positive function of $\theta$. In a different context related to
	string theory, it may be shown that every tachyon condensate model can be interpreted as a 3+1
	brane moving in a 4+1 bulk \cite{bilic4,bilic5,gorini}.

It may be easily shown that the tachyon DE equation of state 
	$w_{\rm DE}$ in standard cosmology
 is always greater than $-1$, i.e., it is never phantom-like. 
However,  a phantom-like behaviour of an effective DE is not a priori excluded in a modified cosmology that substantially deviates from the standard one, as is, for example, a holographic braneworld cosmology -- a subject of investigation in this paper.
The parameterization $w=w_0+ w_a(1-a)$ of the late-time DE equation of state,
where $w_0$ and $w_a$ are constants, 
proposed by Chevallier and Polarski \cite{chevallier} and Linder \cite{linder}, and referred to as the CPL parameterization,
has been widely exploited in the literature (see, e.g., \cite{dinda} and references therein).
A model-independent analysis using CPL parameterization combined with CMB+DESI DR2+Pantheon data seems to favor 
the so-called {\em phantom crossing} scenario, although there are different suggestions \cite{dinda,dinda2,giare}.

	We perform numerical calculations of signatures of possible observable deviations from the standard $\Lambda$CDM cosmology at late times. In view of recent observational evidence indicating that DE may evolve with time, we confront the model with the baryon acoustic oscillation (BAO) measurements from the second data release (DR2) of the Dark Energy Spectroscopic Instrument (DESI) \cite{desi}, which comprise $13$ distance measurements at effective redshifts $0.3\lesssim z\lesssim2.3$. We perform a Bayesian analysis \cite{feroz,padilla}: the posterior distribution of the model parameters (the cold DM density parameter $\Omega_{\rm DM}$, the Hubble constant, the holographic parameter $\alpha$, the initial field velocity $\eta_{\rm in}$, and, for two of the potentials, a shape parameter $\lambda$) is sampled with the Markov chain Monte Carlo (MCMC) method, using an affine-invariant ensemble sampler \cite{emcee,goodmanweare}, a variant of the Metropolis--Hastings algorithm. From the samples, we obtain the marginalized posterior medians with their credible intervals, the posterior bands of $H(z)$ and $w_{\rm DE}(z)$, and the maximum a posteriori (MAP) point, i.e., the parameter values with the highest posterior probability.

The remainder of the paper is organized as follows. In the next section, Sec.\ \ref{tachyon}, we present a brief review of the tachyon model.
In Sec.\ \ref{holographic} we describe the holographic cosmology governed by cold DM and a tachyon field as a model of DE.
In Sec.\ \ref{selected} we introduce the set of potentials and present the numerical results. Sec. \ref{sec:mcmc} is devoted to a brief description of our MCMC analysis. Finally, in  Sec.\ \ref{discussion} we present a summary and concluding comments.

	\section{Tachyon dark energy with cold dark matter}
\label{tachyon}
	In this section, we briefly review the field-theoretical description of tachyon DE in addition to pressureless matter, which, from now on, we refer to as cold DM.
	Cold DM can be described by a Lagrangian with two scalar fields \cite{brown,lim,Bilic:2013dda,babichev}
	\begin{equation}
		\mathcal{L}_{\rm DM}=\frac12 \Phi (g^{\mu\nu}\chi_{,\mu}\chi_{,\nu}-1) ,
	\end{equation}
	where the fields $\Phi$ and $\chi$ have the dimensions $L^{-4}$ and $L$, respectively.
	The equations of motion are
	\begin{equation}
		g^{\mu\nu}\chi_{,\mu}\chi_{,\nu}=1, \qquad 	(\sqrt{-g}\Phi g^{\mu\nu}\chi_{,\nu})_{;\mu}=0.
		\label{eq2}
	\end{equation}
	The covariant Hamiltonian is given by
	\begin{equation}
		\mathcal{H}_{\rm DM}=\pi_\chi^\mu\chi_{,\mu} -\mathcal{L}_{\rm DM}=
		\frac12 \Phi (g^{\mu\nu}\chi_{,\mu}\chi_{,\nu}+1)	=\frac12\left( \frac{\pi_\chi^2}{\Phi}+\Phi\right)
	\end{equation}
	where
	\begin{equation}
		\pi_\chi^\mu=\frac{\partial\mathcal{L}}{\partial \chi_{,\mu}}=\Phi g^{\mu\nu} \chi_{,\nu},
		\quad\quad
		\pi_\chi^2=g_{\mu\nu}\pi_\chi^\mu\pi_\chi^\nu .
	\end{equation}
The pressure and energy density of a fluid are defined as the {\em on-shell} (OS) Lagrangian and Hamiltonian, respectively. Hence, 
	\begin{equation}
		p_{\rm DM}\equiv\left. \mathcal{L}_{\rm DM}\right|_{\rm OS}=\frac12 \Phi (g^{\mu\nu}\chi_{,\mu}\chi_{,\nu}-1)=0,
		\label{eq3}
	\end{equation}
	\begin{equation}
		\rho_{\rm DM} \equiv \left. \mathcal{H}_{\rm DM}\right|_{\rm OS}=
		\frac12 \Phi (g^{\mu\nu}\chi_{,\mu}\chi_{,\nu}+1)=\Phi,
	\end{equation}
	where we have employed the first equality of (\ref{eq2}).

Next, consider the model of DE described by the Lagrangian (\ref{eq0000}) supplemented by cold DM.
	The total matter Lagrangian is
	\begin{equation}
		\mathcal{L} = \mathcal{L}_{\rm tach} + \mathcal{L}_{\rm DM}=- V(\theta)
		\sqrt{1-X} +\frac12 \Phi (g^{\mu\nu}\chi_{,\mu}\chi_{,\nu}-1) ,
		\label{eq000}
	\end{equation}
	where $\theta$ is a scalar field of dimension of length,
	and
	\begin{equation}
		X=g^{\mu\nu}\theta_{,\mu}\theta_{,\nu}.
		\label{eq0042}
	\end{equation}
	The covariant Hamiltonian associated with (\ref{eq000}) is given by \cite{bilicJCAP}
	\begin{equation}
		{\cal{H}} = V\sqrt{1+\eta^2} + \frac12\left( \frac{\pi_\chi^2}{\Phi}+\Phi\right),
		\label{eq0001}
	\end{equation}
	where
	\begin{equation}
		\eta= V^{-1}\sqrt{g_{\mu\nu}\pi_\theta^\mu\pi_\theta^\nu}, \quad\quad \pi_\chi =\sqrt{g_{\mu\nu}\pi_\chi^\mu\pi_\chi^\nu}
		\label{eq2118}
	\end{equation}
	are magnitudes of the conjugate momenta $\pi_\theta^\mu$ and $\pi_\chi^\mu$ related to $\theta_{,\mu}$ and $\chi_\mu$  via
	\begin{equation}
		\pi_\theta^\mu=
		\frac{\partial{\cal{L}}}{\partial\theta_{,\mu}},  \quad\quad
		\pi_\chi^\mu=	\frac{\partial{\cal{L}}}{\partial\chi_{,\mu}},
		\label{eq2119}
	\end{equation}
as usual.
	From the covariant Hamilton equations
	\begin{equation}
		\theta_{,\mu}=\frac{\partial{\cal{H}}}{\partial\pi_\theta^\mu},
		\quad\quad
		{\pi_\theta^\mu}_{;\mu}=-\frac{\partial{\cal{H}}}{\partial\theta} ,
		\quad\quad
		{\pi_\chi^\mu}_{;\mu}=-\frac{\partial{\cal{H}}}{\partial\chi} ,
		\label{eq0011}
	\end{equation}
	we obtain three first-order differential equations
	\begin{equation}
		\dot \theta=\frac{\eta}
		{\sqrt{1+\eta^2}},
		\label{eq003}
	\end{equation}
	\begin{equation}
		\dot \eta=-3H\eta
		-\frac{V_{,\theta}}{V}
		\sqrt{1+\eta^2}  ,
		\label{eq004}
	\end{equation}
	\begin{equation}
		\dot \pi_\chi=-3H\pi_\chi,
		\label{eq0004}
	\end{equation}
	together with
	\begin{equation}
		\dot{a} =aH ,
	\end{equation}
where the overdot denotes a derivative with respect to time and the subscript $,\theta$ in \eqref{eq004}  denotes a derivative with respect to the field $\theta$.  Since
the conjugate field magnitude $\eta$, according to \eqref{eq003}, measures how the tachyon field $\theta$  changes with time, we will refer to $\eta$ as the {\em tachyon field velocity}.

	As usual, the {\em on-shell} Lagrangian and Hamiltonian are identified  with the pressure and energy density, respectively,
	\begin{equation}
		p\equiv \left.\mathcal{L}\right|_{\rm OS}=-V\sqrt{1-X} =-\frac{V}{\sqrt{1+\eta^2}}
		=p_{\rm DE},
		\label{eq0081}
	\end{equation}
	\begin{equation}
		\rho\equiv \left. \mathcal{H}\right|_{\rm OS}=\frac{V}{\sqrt{1-X}}+\Phi=V\sqrt{1+\eta^2}+\pi_\chi
		=\rho_{\rm DE}+\rho_{\rm DM} ,
		\label{eq008}
	\end{equation}
where $X=\dot{\theta}^2$ in comoving frame. In Eq.\ (\ref{eq0081}), the dark matter term  $\mathcal{L}_{\rm DM}|_{\rm OS}$ is absent  due to (\ref{eq3}).

The tachyon DE equation of state 
\begin{equation}
	w_{\rm DE} =\frac{p_{\rm DE}}{\rho_{\rm DE}}=-\frac{1}{1+\eta^2}
	\end{equation}
is always $w_{\rm DE} >-1$, i.e., is never phantom-like in standard cosmology. 
However, it is not excluded that a phantom-like behaviour of an effective DE  manifests itself in a modified cosmology such as a holographic braneworld cosmology, which we discuss in the next section. 

	\section{Holographic tachyon cosmology}
	\label{holographic}

	Now we assume that our Universe is a holographic braneworld, i.e., a  3+1-brane located on the holographic boundary of an asymptotically AdS$_5$ bulk
	as in Refs. \cite{apostolopoulos,bilic1}.
	Furthermore, we assume that the holographic braneworld is a general
	FRW Universe with line element
	\begin{equation}
		ds^2=g_{\mu\nu}dx^\mu dx^\nu=dt^2-a^2(t) d\Sigma^2_k,
		\label{eq0012}
	\end{equation}
	where 
	\begin{equation}
		d\Sigma^2_k=dr^2+R_0^2\frac{\sin^2(\sqrt{k}r/R_0)}{k}(d\psi^2+\sin^2 \psi\, d\varphi^2)
	\end{equation}
	is the spatial line element for a
	closed ($k=1$), open hyperbolic ($k=-1$), or open flat ($k=0$) space, and
$R_0$ is the spatial curvature radius of the Universe today.
	It is customary to quantify the spatial curvature of the Universe by the curvature density parameter $\Omega_k$ related to the
	radius $R_0$ and today's Hubble rate $H_0$ as
	\begin{equation}
		\Omega_k=-\frac{k}{R_0^2H_0^2}.
		\label{eq3011}
	\end{equation}
	Next, we employ the holographic Friedmann equations \cite{apostolopoulos,bilic1}.
	\begin{equation}
		H^2 +\frac{k}{R_0^2 a^2}-\frac{\ell^2}{4}\left(H^2 +\frac{k}{R_0^2 a^2}\right)^2=
		\frac{8\pi G }{3}\rho,
		\label{eq115}
	\end{equation}
	\begin{equation}
		\left( \dot{H} -\frac{k}{R_0^2 a^2}\right) \left[1-\frac{\ell^2}{2}\left(H^2 +\frac{k}{R_0^2 a^2}\right)\right]=
		-4\pi G (p+\rho).
		\label{eq119}
	\end{equation}
	where $\ell$ is an appropriate length scale. In the original holographic braneworld, $\ell$ is related to the AdS$_5$ radius. Here we consider $\ell$ as a free length scale and require that the second term on the left-hand side of Eq.\ (\ref{eq115}) gives a
	nonnegligible contribution today.
	Equations (\ref{eq115}) and (\ref{eq119}) imply
	\begin{equation}
		\dot{\rho}+3H(p+\rho)=0,
		\label{eq3109}
	\end{equation}
	which also follows from energy-momentum conservation
	${T^{\mu\nu}}_{;\nu}=0$.

	Equations (\ref{eq115}) and (\ref{eq119}) can be written in the usual FRW form
	\begin{equation}
		H^2 +\frac{k}{R_0^2 a^2}=\frac{8\pi G}{3}  \rho_{\rm eff},
		\label{eq0009}
	\end{equation}
	\begin{equation}
		\dot{H} -\frac{k}{R_0^2 a^2}=-4\pi G ( p_{\rm eff}+ \rho_{\rm eff}),
		\label{eq0119}
	\end{equation}
	where
	\begin{equation}
		\rho_{\rm eff}=
		\frac{3}{4\pi G\ell^2}\left(1\pm\sqrt{1-\frac{8\pi G\ell^2}{3}\rho}\right)
		=\frac{3}{4\pi G\ell^2}\left(1\pm\sqrt{1-8\pi G\ell^2(V\sqrt{1+\eta^2}+\pi_\chi)/3}\right)
		\label{eq0007}
	\end{equation}
	and
	\begin{equation}
		p_{\rm eff}=\frac{p+\rho}{1-\ell^2(H^2+k/(R_0a)^2)/2}- \rho_{\rm eff}=
		\mp \frac{V\eta^2+\pi_\chi\sqrt{1+\eta^2}}{\sqrt{1+\eta^2}\sqrt{1-8\pi G\ell^2(V\sqrt{1+\eta^2}+\pi_\chi)/3}}- \rho_{\rm eff} .
		\label{eq0008}
	\end{equation}
	To extract the effective DE equation of state, we will assume $\rho_{\rm DM, eff}=\rho_{\rm DM}=\pi_\chi$
	and that effective DM remains pressureless,
	i.e., $p_{\rm DM,eff}=0$. We find
	\begin{equation}
		w_{\rm DE}=\frac{ p_{\rm eff}}{ \rho_{\rm eff}-\pi_\chi}=-1-\frac{\pi_\chi}{ \rho_{\rm eff}-\pi_\chi}
		\mp \frac{V\eta^2+\pi_\chi\sqrt{1+\eta^2}}{( \rho_{\rm eff}-\pi_\chi)\sqrt{1+\eta^2}\sqrt{1-8\pi G\ell^2(V\sqrt{1+\eta^2}+\pi_\chi)/3}}.
		\label{eq1008}
	\end{equation}
	Hence, we can write
	\begin{equation}
		w_{\rm DE}=-1 +\Delta_w ,
		\label{eq100}
	\end{equation}
	where the quantity
	\begin{equation}
		\Delta_w=-\frac{\pi_\chi}{ \rho_{\rm eff}-\pi_\chi}
		\mp \frac{V\eta^2+\pi_\chi\sqrt{1+\eta^2}}{( \rho_{\rm eff}-\pi_\chi)\sqrt{1+\eta^2}\sqrt{1-8\pi G\ell^2(V\sqrt{1+\eta^2}+\pi_\chi)/3}}
	\end{equation}
	is the dynamical departure of effective DE from the cosmological constant equation of state $w_\Lambda=-1$.

	\subsection{Estimation of the parameters and initial values}
	\label{parameters}
	To solve equations (\ref{eq003})--(\ref{eq0004}),
	it is important to fix the physical ranges of the model parameters and choose correct initial values for $\eta$ and $\pi_\chi$.

We first look for a desirable value of the constant
	$\ell$ in Eqs.\ (\ref{eq115}) and (\ref{eq119}).  We consider $\ell$ as a free length scale and require that the last term on the left-hand side of Eq.\ (\ref{eq115}) gives a
	nonnegligible contribution today. For example, we require that this term divided by the first term is
	of the order $10^{-4}$ or larger, i.e., we require $\ell^2H^2|_{a=1}\geq 10^{-4}$. Hence,
	\begin{equation}
		\ell^2H^2|_{a=1}=\ell^2 H_0^2=\left(\frac{\ell}{1.267\cdot 10^{26} {\rm m}}\right)^2
		\geq 10^{-4}.
	\end{equation}
	This gives an estimate
	\begin{equation}
		\ell \geq 1.267\times 10^{24}\,{\rm m} = 41\,{\rm Mpc}.
	\end{equation}
For numerical purposes,	instead of $\ell$ we introduce a dimensionless parameter
	$\alpha=\ell H_0$ of order $\alpha\sim 10^{-2}$.

It is convenient to integrate starting from today, i.e., from $a=1$.
	With the assumption that near $a=1$ we have $V\approx {\rm const}= V_{\rm in}$, we can solve
	these equations analytically in terms of the cosmological scale and find
	\begin{equation}
		\dot{\theta}=\frac{c_\eta}{\sqrt{a^6+c_\eta^2}},
		\label{eq206}
	\end{equation}
	\begin{equation}
		\eta=\frac{c_\eta}{a^3}, \quad\quad \pi_\chi=\frac{c_\pi}{a^3}\rho_{\rm cr} ,
		\label{eq006}
	\end{equation}
	where $c_\eta\equiv \eta_{\rm in}$ and $c_\pi\equiv\pi_{\chi{\rm in}}/\rho_{\rm cr}$ are dimensionless constants and 
\begin{equation}
		\rho_{\rm cr}=\frac{3H_0^2}{8\pi G}
	\end{equation}
is the critical density.

The constant  $c_\pi$ is immediately identified as $c_\pi=\Omega_{\rm DM}$
	since $\pi_\chi=\rho_{\rm DM}=\Omega_{\rm DM}\rho_{\rm cr} a^{-3}$.
	Regarding the constant $c_\eta$, and in turn the initial $\eta_{\rm in}=c_\eta$,  its admissible interval can be inferred using  (\ref{eq008})
	and comparison with $\Lambda$CDM in the interval between $a=a_{\rm eq}$ and  $a=1$,
	where $a_{\rm eq}\simeq 10^{-4}$ is the cosmological scale at the radiation-matter equality.
	At $a=1$
	\begin{equation}
		\rho_{\rm DE}= V_{\rm in}\sqrt{1+c_\eta^2}=\Omega_{\rm DE}\rho_{\rm cr},
		\label{eq041}
	\end{equation}
	so at an arbitrary $a$ we have
	\begin{equation}
		\rho_{\rm DE}=  V_{\rm in}\sqrt{1+c_\eta^2/a^6}= \Omega_{\rm DE}\rho_{\rm cr} \frac{\sqrt{1+c_\eta^2/a^6}}{\sqrt{1+c_\eta^2}} .
		\label{eq43}
	\end{equation}
	Dividing (\ref{eq43}) by $\rho_{\rm DM}=\Omega_{\rm DM}\rho_{\rm cr} a^{-3}$ we find
	\begin{equation}
		\frac{\rho_{\rm DE}}{\rho_{\rm DM}}=
		\frac{\Omega_{\rm DE}}{\Omega_{\rm DM}} \frac{\sqrt{a^6+c_\eta^2}}{\sqrt{1+c_\eta^2}}.
	\end{equation}
	Thus, we have
	\begin{equation}
		\frac{\rho_{\rm DE}}{\rho_{\rm DM}}
		\simeq \frac{\Omega_{\rm DE}}{\Omega_{\rm DM}} \frac{c_\eta}{\sqrt{1+c_\eta^2}}, \quad {\mbox{for}} \quad  a^3\ll c_\eta ,
	\end{equation}
	and
	\begin{equation}
		\frac{\rho_{\rm DE}}{\rho_{\rm DM}}
		\simeq \frac{\Omega_{\rm DE}}{\Omega_{\rm DM}} \frac{a^3}{\sqrt{1+c_\eta^2}}, \quad {\mbox{for}} \quad  a^3\gg c_\eta .
		\label{eq043}
	\end{equation}
	For comparison,
	in $\Lambda$CDM,   after the radiation-matter equality, DM dominates DE
	by a factor of $a^{-3}$ in the regime $a_{\rm eq}< a \ll 1$.
	In our model, DM dominates DE by
	a factor of $a^{-3}$ in the regime  $ c_\eta\ll a^3 < 1$ (Eq.\ (\ref{eq043})).
	This suggests the initial value $\eta_{\rm in}=c_\eta$ to be preferably in the range $a_{\rm eq}\ll \eta_{\rm in}\ll 1$.
In numerical calculations, we explore the prior interval $10^{-3} \leq \eta_{\rm in}\leq 10$ for all potentials.

	The value $ V_{\rm in}$ of the potential $V$ at the initial point  $a=1$  is fixed by the requirement 
$\rho_{\rm eff}|_{a=1}/\rho_{\rm cr}+\Omega_k=1$.
	Using (\ref{eq0007}) we find
	\begin{equation}
		V_{\rm in}= \frac{\Omega_{\rm DE}-\alpha^2 (1-\Omega_k)^2/4}{\sqrt{1+\eta_{\rm in}^2}} \rho_{\rm cr},
		\label{eq1010}
	\end{equation}
	where
	\begin{equation}
		\Omega_{\rm DE}=1-\Omega_{\rm DM}-\Omega_k .
	\end{equation}

\section{Selected potentials}\label{sec:potentials}
\label{selected}
In this section we study dynamical DE for a few typical tachyon potentials.
The potentials are written in terms of the dimensionless field $\vartheta\equiv H_0\theta$, and $\tilde V\equiv V/\rho_{\rm cr}$.

\begin{figure*}[h]
\centering
\begin{subfigure}{0.48\textwidth}
\centering
\includegraphics[width=\linewidth]{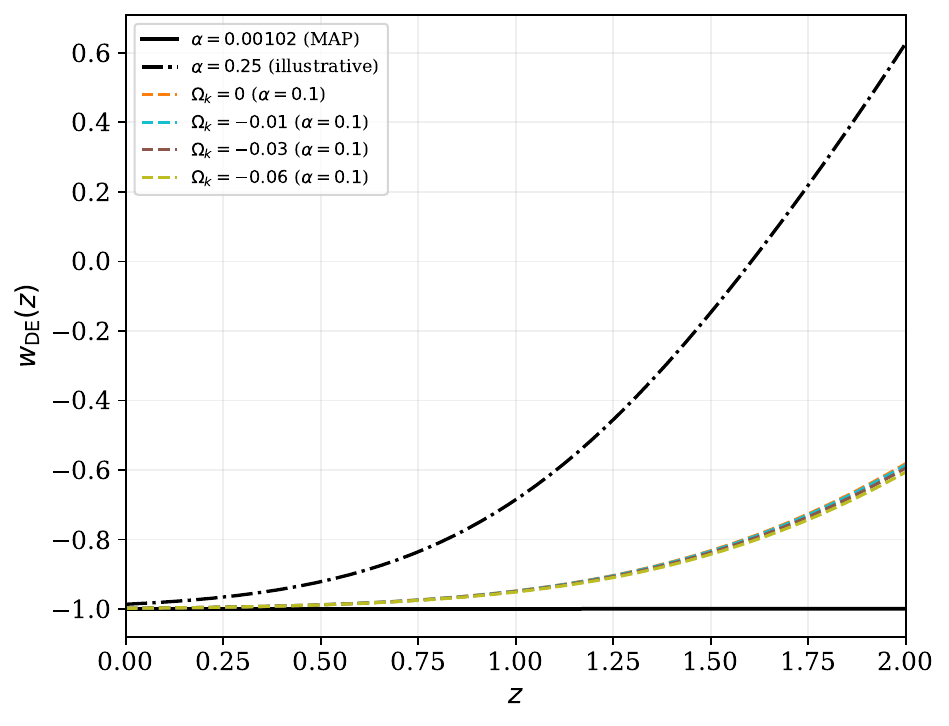}
\caption{\footnotesize The plot uses MAP parameters 
(Table \ref{tabMAP}) $\Omega_{\rm DM}=0.2975$, $H_0=68.86$~km/s/Mpc, $\theta_{\rm in}=0$ (fixed), $\eta_{\rm in}=1.13\times10^{-3}$, with $\alpha=1.02\times10^{-3}$ (full black line) and, for comparison,  the illustrative value $\alpha=0.25$ (dash-dotted black). The dashed colored lines are computed for $\Omega_k=0$, $-0.01$, $-0.03$ and $-0.06$, with $\alpha=0.1$ and the same MAP values of the other parameters.\\\\}
		\label{figOk0}
\end{subfigure}
\hfill
\begin{subfigure}{0.50\textwidth}
\centering
\includegraphics[width=\linewidth]{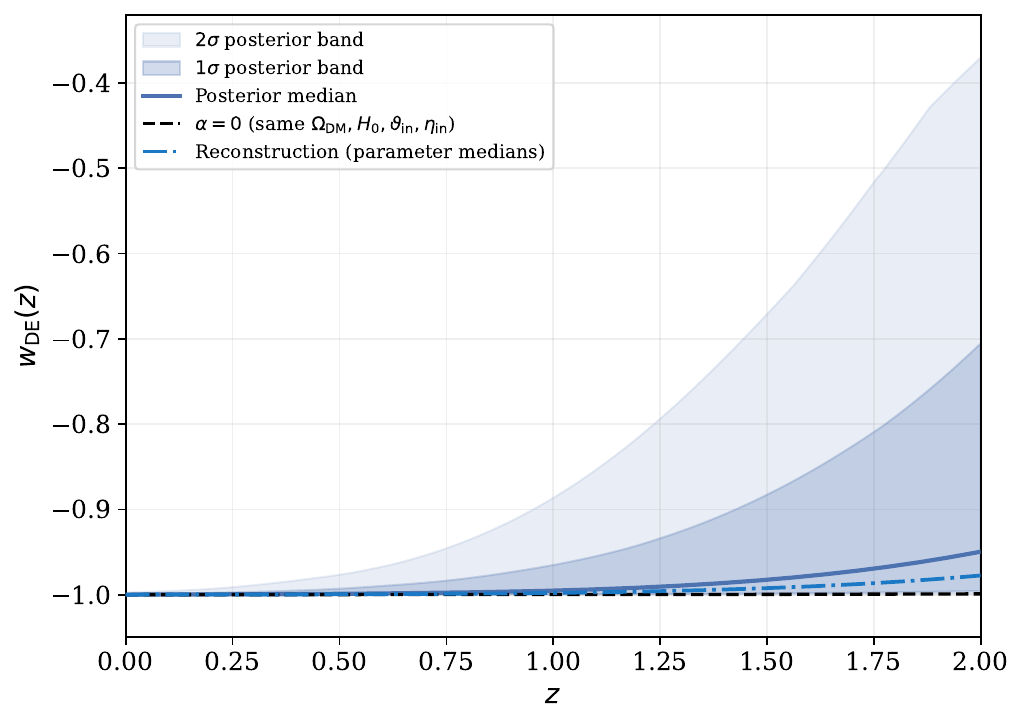}
\caption{\footnotesize The solid blue line is posterior median $w_{\rm DE}(z)$  from MCMC analysis. The shaded bands are the $1\sigma$ (68\%) and $2\sigma$ (95\%) credible intervals from the same MCMC posterior distribution. The dashed line is the computed $w_{\rm DE}(z)$ for the standard tachyonic model ($\alpha=0$), with the same $\Omega_{\rm DM}$, $H_0$, $\eta_{\rm in}$ as the MAP sample. The dash-dotted line is a reconstructed trajectory using the posterior-median parameters: $\Omega_{\rm DM}=0.2951$, $H_0=68.73$~km/s/Mpc, $\alpha=3.10\times10^{-3}$, $\eta_{\rm in}=5.56\times10^{-3}$. The MAP parameters are $\Omega_{\rm DM}=0.2975$, $H_0=68.86$~km/s/Mpc, $\alpha=1.02\times10^{-3}$, $\eta_{\rm in}=1.13\times10^{-3}$. }
\label{fig4}
\end{subfigure}
\caption{\footnotesize Effective DE equation of state versus $z$ in a model with constant tachyon potential $V=V_0$.}
\label{fig1}
\end{figure*}

	\subsection{Constant potential}

	Consider first the tachyon Lagrangian with a constant potential
	\begin{equation}
		V=V_{0}=\rm{const}.
		\label{00}
	\end{equation}
	In this case, the analytical solutions to the Hamilton equations (\ref{eq003})--(\ref{eq0004}) as functions of  $a$ are already found and given by (\ref{eq206})--(\ref{eq006}).

\begin{figure*}[h]
\centering
\begin{subfigure}{0.49\textwidth}
\centering
\includegraphics[width=\linewidth]{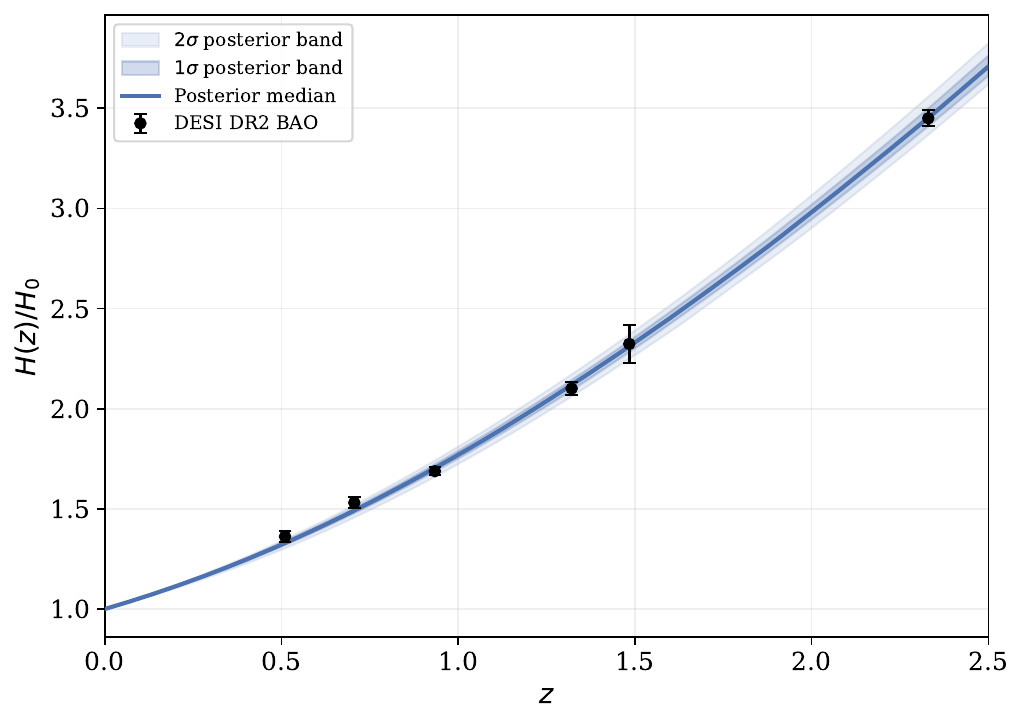}
		\caption{\footnotesize Hubble rate prediction.  The solid line is the posterior median $H(z)/H_0$ from MCMC analysis. The shaded bands are the $1\sigma$ and $2\sigma$ credible intervals. The black points are DESI DR2 BAO \cite{desi} measurements of $D_H(z)/r_d$ converted to $H(z)/H_0$ using the posterior-median $H_0$ and $r_d$. \\\\\\}
\label{fig6}
\end{subfigure}
\hfill
\begin{subfigure}{0.49\textwidth}
\centering
\includegraphics[width=\linewidth]{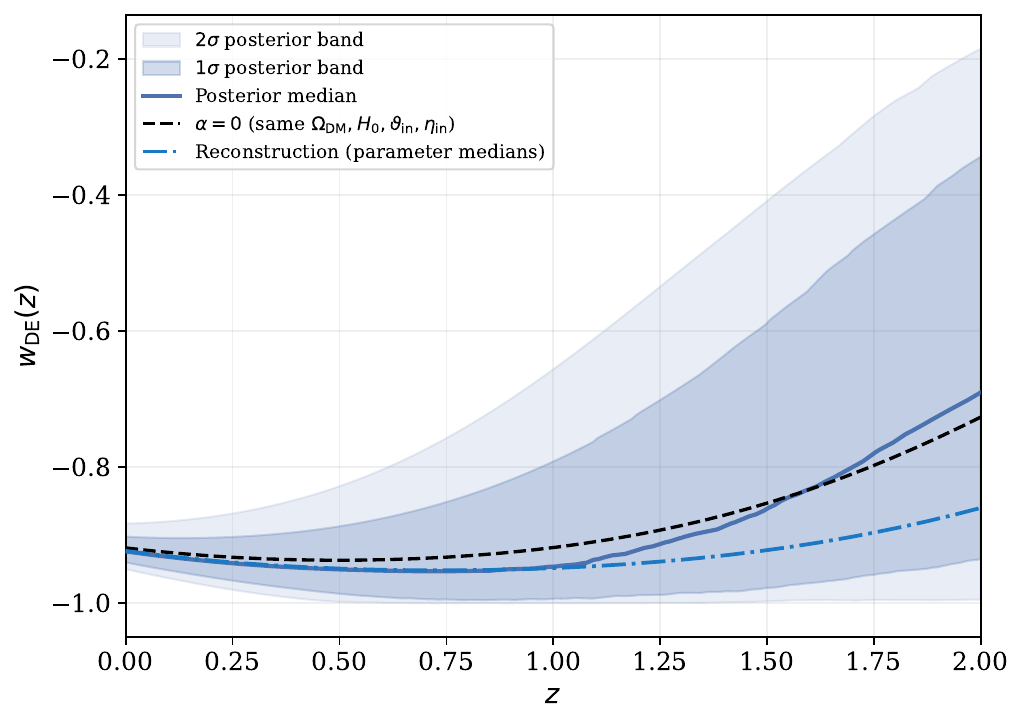}
		\caption{\footnotesize Effective DE equation of state. The solid blue line is the posterior median $w_{\rm DE}(z)$  from MCMC analysis, and the shaded bands are the $1\sigma$ and $2\sigma$ credible intervals from the same MCMC posterior distribution. The dashed line is the computed $w_{\rm DE}(z)$ for the standard tachyonic model ($\alpha=0$), with the same $\Omega_{\rm DM}$, $H_0$, $\eta_{\rm in}$ as the MAP sample. The dash-dotted line is a single reconstructed trajectory using the posterior-median value of each parameter (see the text for details).}
		\label{fig7}
\end{subfigure}
\caption{\footnotesize Hubble rate and effective DE equation of state for the tachyon potential $V=V_0e^{-\vartheta}$.
The MAP parameters are $\Omega_{\rm DM}=0.2935$, $H_0=66.77$~km/s/Mpc, $\alpha=1.82\times10^{-4}$, $\eta_{\rm in}=0.298$. }
\label{fig0}
\end{figure*}

	It is well known that the tachyon Lagrangian with a constant potential
	describes DE with the Chaplygin gas equation of state \cite{bilic}.
	Using (\ref{eq0081}) and  (\ref{eq008}) with (\ref{eq006}) we find the DE pressure and energy density as
	\begin{equation}
		p_{\rm DE} =-\frac{V_0}{\sqrt{1+c_\eta^2/a^6}},
		\label{eq081}
	\end{equation}
	\begin{equation}
		\rho_{\rm DE}=V_0\sqrt{1+c_\eta^2/a^6}.
		\label{eq08}
	\end{equation}
	Hence, the Chaplygin gas equation of state
	\begin{equation}
		p_{\rm DE}=-	\frac{V_0^2}{\rho_{\rm DE}}
		\label{eq09}
	\end{equation}
	follows, as it should.

	In standard cosmology ($\alpha=0$) we find a simple expression for $w_{\rm DE}$
	as a function of $c_\eta$ and $a\equiv 1/(1+z)$,
	\begin{equation}
		w_{\rm DE}\equiv \frac{p_{\rm DE}}{\rho_{\rm DE}}=-\frac{1}{1+c_\eta^2/a^6}.
		\label{010}
	\end{equation}
	The Chaplygin gas model was considered as an alternative to quintessence  \cite{kamenshchik,fabris} or as a model
	for unification of DE and DM \cite{bilic,bento}.
	It has been shown that the CMB anisotropy \cite{carturan} and large-scale structure analyses \cite{multamaki,sandvik}
disfavor both scenarios.
Nevertheless, we shall use this model as a guiding tool for studying more realistic tachyon
	models of DE in the holographic braneworld cosmology.

	In holographic cosmology ($\alpha>0$), using Eqs.\ (\ref{eq0007} ) and  (\ref{eq0008}),  we find
	\begin{equation}
		\rho_{\rm eff}
		=\frac{2}{\alpha^2}\left(1-\sqrt{1-\alpha^2(\tilde{V}_0\sqrt{a^6+c_\eta^2}+
		\Omega_{\rm DM})/a^3}\right)\rho_{\rm cr} ,
		\label{eq3007}
	\end{equation}
	\begin{equation}
		p_{\rm eff}=
		\frac{V_0 c_\eta^2/a^3+\sqrt{1+c_\eta^2/a^6}\,\Omega_{\rm DM}\rho_{\rm cr}}{\sqrt{a^6+c_\eta^2}
		\sqrt{1-\alpha^2(\tilde{V}_0\sqrt{a^6+c_\eta^2}+\Omega_{\rm DM})/a^3}}-\rho_{\rm eff},
	\end{equation}
	where $ \tilde{V}_0\equiv V_0/\rho_{\rm cr}$ can be evaluated using Eq.\ (\ref{eq1010}) in which $V_{\rm in}$ is identified with $V_0$.

	The MAP (maximum a posteriori) solutions, i.e., those for the parameter values with the highest posterior probability in the MCMC analysis of Sec.\ \ref{sec:mcmc} (Table \ref{tabMAP}), are shown for this potential in Fig.\ \ref{figOk0}, also showing the effect of $\Omega_k<0$, and the MCMC posterior predictions $w_{\rm DE}(z)$ in Fig.\ \ref{fig4}.
The prior ranges are given in Table \ref{tabPriors}.
 As shown in Fig.\ \ref{figOk0},
the effect of nonvanishing $\Omega_k$ is practically unrecognizable: for $\alpha=0.1$, $\Omega_k=-0.06$ lowers $w_{\rm DE}$ by less than $3.1\times10^{-3}$ at $z\le1$ and by $0.024$ at $z=2$, while for the MAP value of $\alpha$ the effect is negligible.

	\subsection{Exponential potential}
Consider the tachyon model with the potential
	\begin{equation}
		V=V_0 e^{-\vartheta}.
	\end{equation}
	This potential was also studied in standard cosmology with tachyon DE \cite{bagla,singh1,singh2}. We do not vary the initial value
and fix $\vartheta_{\rm in}=0$ 
since $\vartheta_{\rm in}\neq 0$ only rescales the amplitude $V_0$.
Equations (\ref{eq003})--(\ref{eq0004}) together with (\ref{eq0009})-(\ref{eq0008}) are  solved numerically
	yielding the results depicted in Fig.\ \ref{fig0}.

\begin{figure*}[h]
\centering
\begin{subfigure}{0.49\textwidth}
\centering
\includegraphics[width=\linewidth]{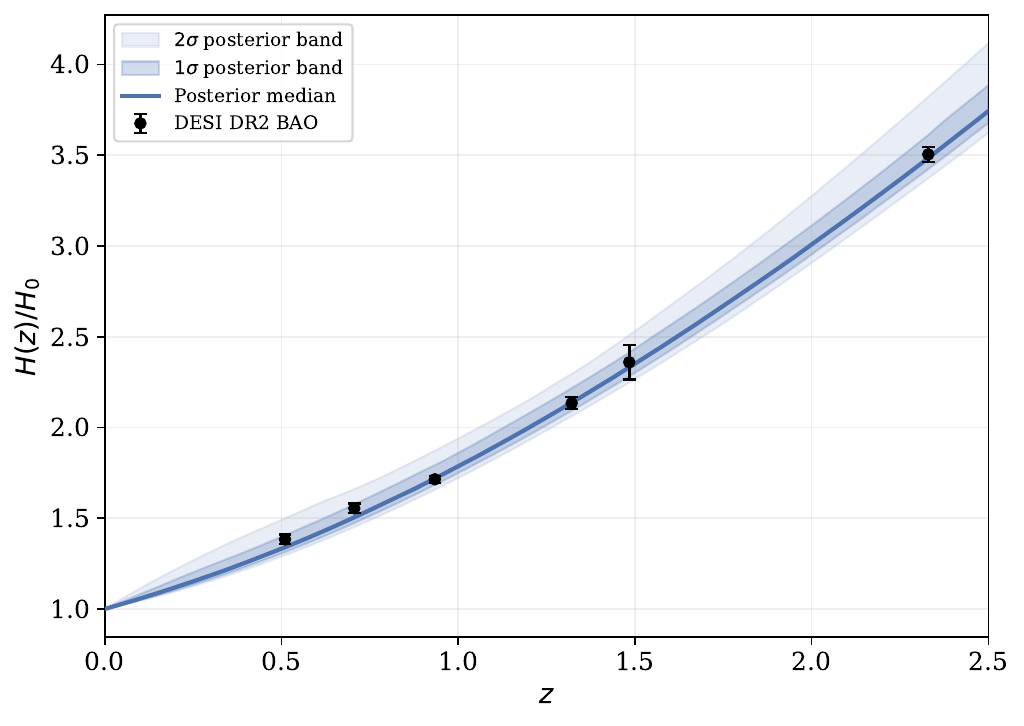}
		\caption{\footnotesize Hubble rate prediction. The solid line is the posterior median $H(z)/H_0$ from MCMC analysis. The shaded bands are the $1\sigma$ and $2\sigma$ credible intervals, and black points are DESI DR2 BAO \cite{desi} measurements of $D_H(z)/r_d$ converted to $H(z)/H_0$ using the posterior-median $H_0$ and $r_d$.}
		\label{figP1b}
\end{subfigure}
\hfill
\begin{subfigure}{0.49\textwidth}
\centering
\includegraphics[width=\linewidth]{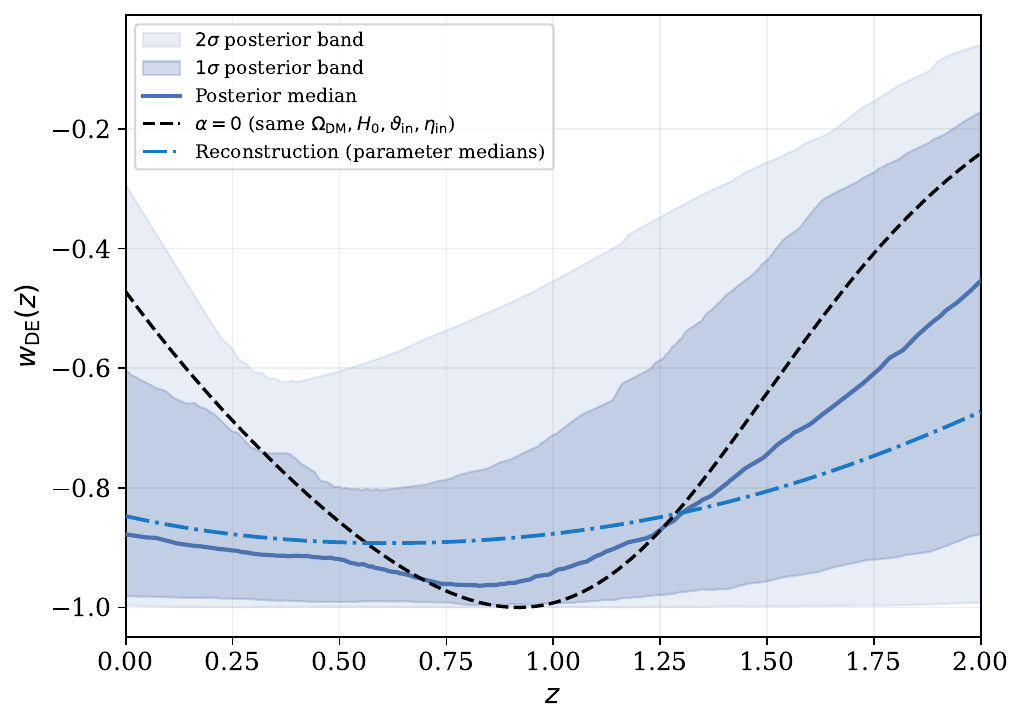}
		\caption{\footnotesize Effective DE equation of state with posterior median from MCMC analysis (solid blue line),  $\alpha=0$ curve for the MAP values of $\Omega_{\rm DM}$, $H_0$, $\eta_{\rm in}$ and $\lambda$ (dashed black), and the reconstruction with the posterior medians given in the text (dash-dotted blue). }
		\label{figP1c}
\end{subfigure}
\caption{\footnotesize Hubble rate and the effective DE equation of state for the tachyon potential $V=V_0e^{-\lambda\vartheta}$.
The MAP parameters are $\Omega_{\rm DM}=0.3143$, $H_0=60.65$~km/s/Mpc, $\alpha=1.08\times10^{-4}$, $\eta_{\rm in}=1.06$, $\lambda=3.60$.}
\label{fig2}
\end{figure*}

The black points with error bars in Figs.\ \ref{fig6}, \ref{figP1b} and \ref{fig9} are not independent $H(z)$ measurements: they are the DESI DR2 BAO \cite{desi} measurements of $D_H(z)/r_d$, converted to $H(z)/H_0$ using the posterior-median $H_0$ and $r_d$. Their error bars include only the BAO measurement uncertainty $\sigma(D_H/r_d)$, not the uncertainty of $r_d$ itself (see Eq.\ (\ref{eqRd})). The other seven of the $13$ DESI DR2 BAO observables used in the likelihood (six $D_M/r_d$ and one $D_V/r_d$) are not shown. MCMC prior ranges are given in Table \ref{tabPriors}. The definitions of the functions $D_H(z)$ and $D_M(z)$ are given in Sec.\ \ref{sec:mcmc}.

The dash-dotted line in Fig.\ \ref{fig7} is a single $w_{\rm DE}(z)$ trajectory obtained by integrating the field equations with the posterior median of each parameter: $\Omega_{\rm DM}=0.2908$, $H_0=67.01$~km/s/Mpc, $\alpha=3.22\times10^{-3}$, $\eta_{\rm in}=0.289$. In contrast, the posterior median (solid line) is obtained pointwise, i.e., separately at each $z$, from the MCMC samples. Note that the $1\sigma$ band lies well above $w_{\rm DE}=-1$ at low redshift, with $w_{\rm DE}(0)\simeq-0.92\pm0.02$, in contrast to the constant potential.

	Next, consider  the exponential potential with a free slope parameter $\lambda$,
	\begin{equation}
		V=V_0 e^{-\lambda\vartheta},
	\end{equation}
	which reduces to the previous case for $\lambda=1$. As before, we set 
$\vartheta_{\rm in}=0$, whereas $\lambda$ is treated as an additional free parameter in the MCMC analysis (Sec.\ \ref{sec:mcmc}). The MCMC analysis is restricted to slopes $0.3\leq\lambda\leq10$, which have observable consequences (Table \ref{tabPriors}). The results are shown in Fig.\ \ref{fig2}. 
The dash-dotted blue line in Fig.\ \ref{figP1c} corresponds to the reconstructed $w_{\rm DE}$ with the posterior medians $\Omega_{\rm DM}=0.2933$, $H_0=65.32$~km/s/Mpc, $\alpha=3.49\times10^{-3}$, $\eta_{\rm in}=0.425$ and $\lambda=1.42$.
The broad $1\sigma$ band -- e.g., at $z=0$ one finds $w_{\rm DE}(0)=-0.85^{+0.26}_{-0.14}$ -- reflects the spread of $\lambda$ along the posterior ridge (see Sec.\ \ref{sec:mcmc}).

	\subsection{Negative powers of $\cosh(\lambda \vartheta)$}
Consider next the tachyon models with the potentials
	\begin{equation}
		V=\frac{V_0}{\cosh \vartheta}.
\label{eq0032}
	\end{equation}
and 
	\begin{equation}
		V=\frac{V_0}{\cosh^2 (\lambda\vartheta)},
\label{eq0033}
	\end{equation}

\begin{figure*}[h]
\centering
\begin{subfigure}{0.49\textwidth}
\centering
\includegraphics[width=\linewidth]{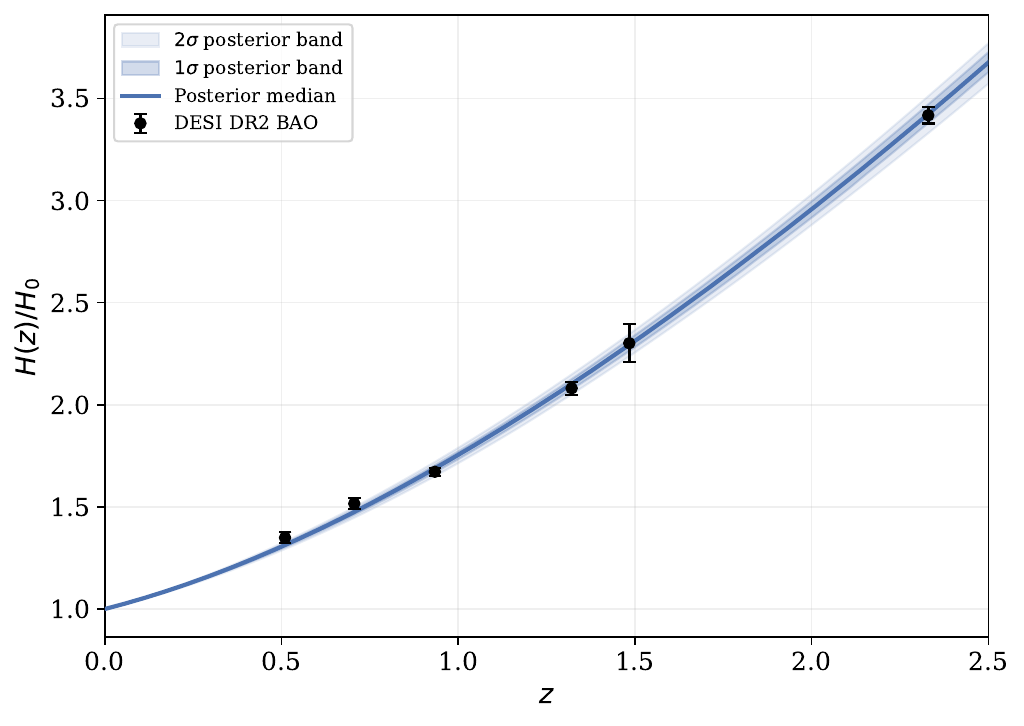}
		\caption{\footnotesize Hubble rate prediction. The solid line is the posterior median $H(z)/H_0$ from MCMC analysis. The shaded bands are the $1\sigma$ and $2\sigma$ credible intervals. The black points are DESI DR2 BAO \cite{desi} measurements of $D_H(z)/r_d$ converted to $H(z)/H_0$ using the posterior-median $H_0$ and $r_d$. }
		\label{fig9}
\end{subfigure}
\hfill
\begin{subfigure}{0.48\textwidth}
\centering
\includegraphics[width=\linewidth]{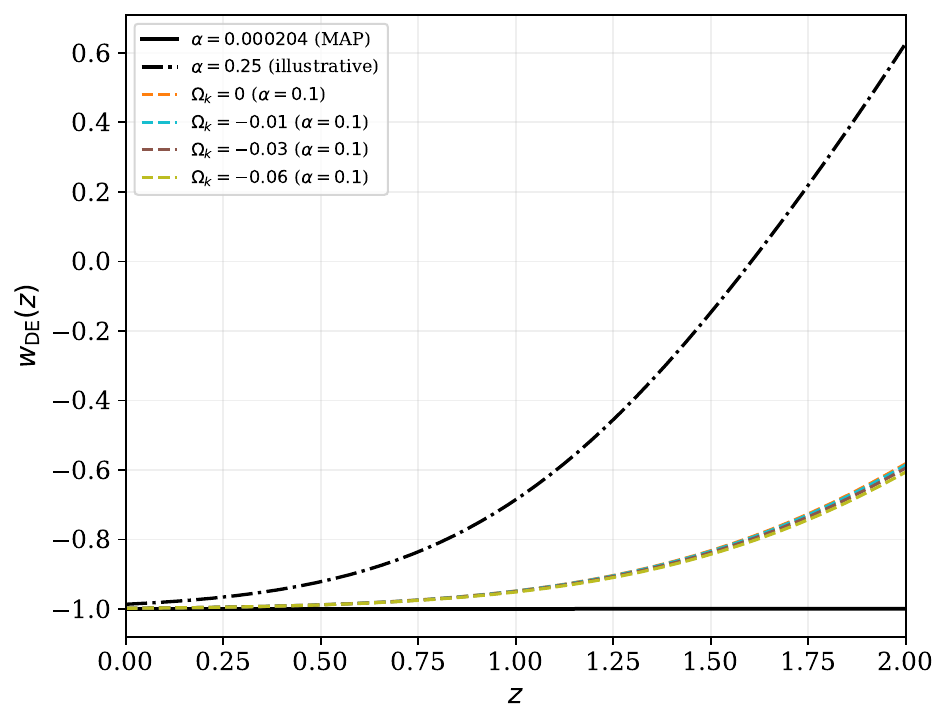}
		\caption{\footnotesize Effective DE equation of state for the MAP parameters (Table \ref{tabMAP}) $\Omega_{\rm DM}=0.2975$, $H_0=68.86$~km/s/Mpc, $\vartheta_{\rm in}=0$ (fixed), $\eta_{\rm in}=1.09\times10^{-3}$. Other lines as in Fig.\ \ref{figOk0}.}
		\label{figOk3}
\end{subfigure}
\caption{\footnotesize Hubble rate and the effective equation of state for the tachyon potential $V=V_0 /\cosh \vartheta$.}
\label{fig3}
\end{figure*}

\begin{figure*}[h]
\centering
\begin{subfigure}{0.49\textwidth}
\centering
\includegraphics[width=\linewidth]{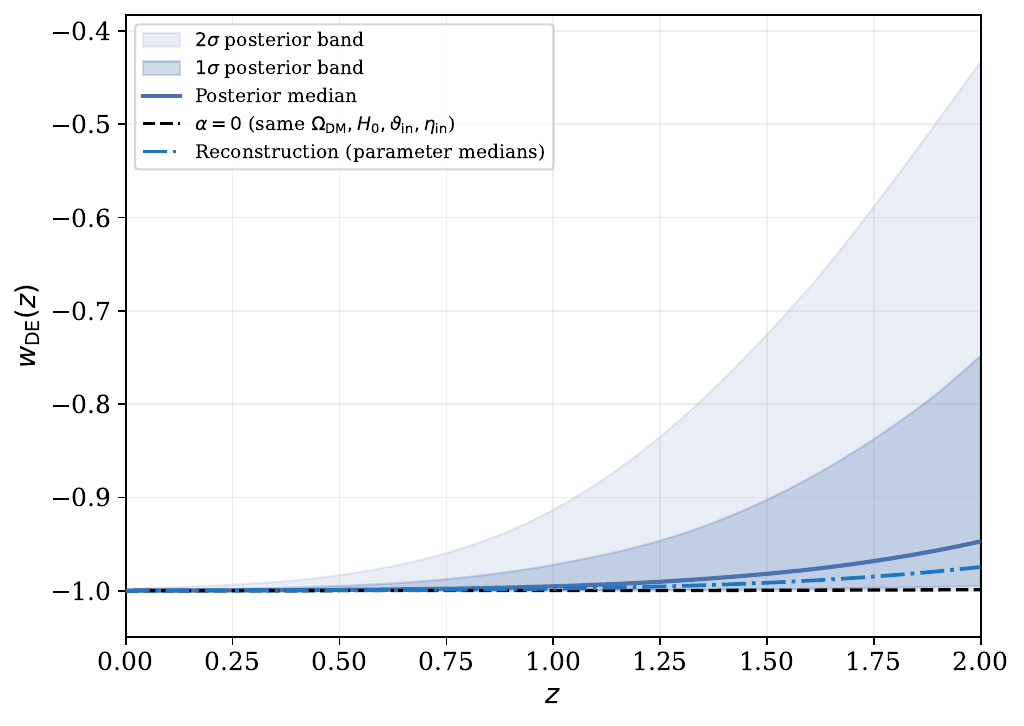}
		\caption{\footnotesize  The dashed line is the computed $w_{\rm DE}(z)$ for the standard tachyonic model, $\alpha=0$, with the same $\Omega_{\rm DM}$, $H_0$, $\eta_{\rm in}$ as the MAP sample; the dash-dotted line is a reconstruction using the posterior-median parameters. } 
\label{fig10}
\end{subfigure}
\hfill
\begin{subfigure}{0.49\textwidth}
\centering
\includegraphics[width=\linewidth]{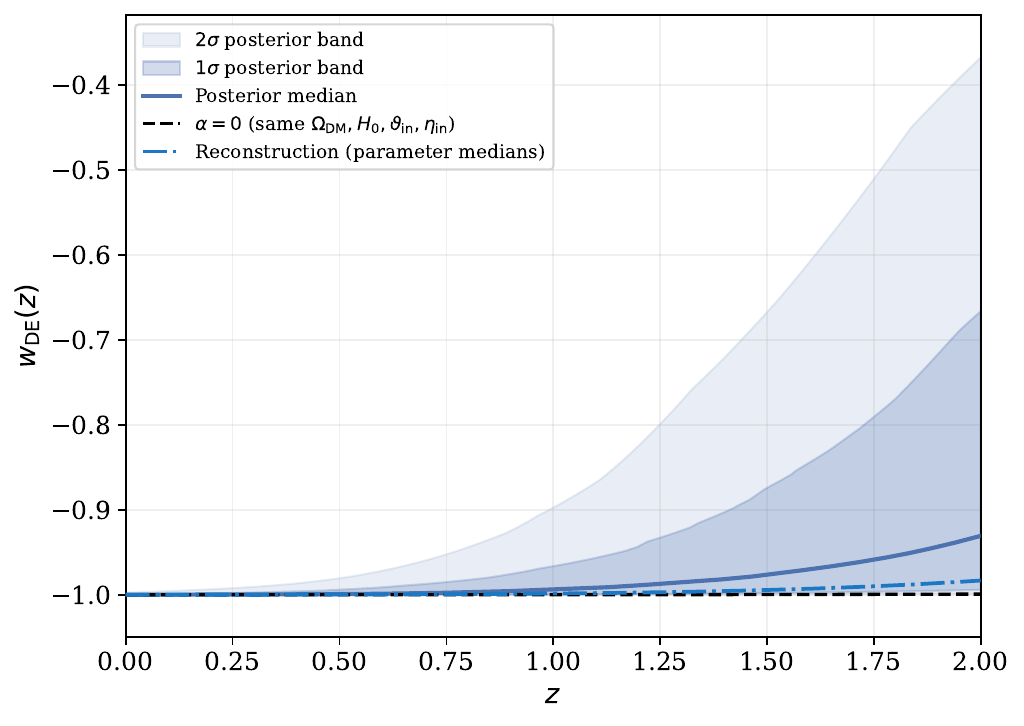}
		\caption{\footnotesize 
The dashed line is the computed $w_{\rm DE}(z)$ for the standard tachyonic model ($\alpha=0$), with the MAP values of $\Omega_{\rm DM}$, $H_0$, $\eta_{\rm in}$ and $\lambda$. The dash-dotted line is a single reconstruction using the posterior medians. 
}
\label{figP6c}
\end{subfigure}
\caption{\footnotesize Effective DE equation of state for the tachyon potentials $V=V_0 /\cosh \vartheta$ (a) and $V=V_0/\cosh^2(\lambda\vartheta)$ (b). The solid blue line is the posterior median $w_{\rm DE}(z)$ from MCMC analysis (see the text for details).
The shaded bands are the $1\sigma$ (68\%) and $2\sigma$ (95\%) credible intervals from the same  MCMC posterior distribution.
}
\label{fig5}
\end{figure*}

	Equations (\ref{eq003})--(\ref{eq0004}) together with (\ref{eq0009})-(\ref{eq0008}) are solved numerically
	yielding the results depicted in Figs.\ \ref{figOk3}-\ref{fig10} for the potential \eqref{eq0032} and  \ref{figP6c} for \eqref{eq0033}.
The curves for different $\Omega_k$ in Fig.\ \ref{figOk3} (computed with $\alpha=0.1$) practically coincide for $z\lesssim1$ (differences below $3.1\times10^{-3}$) and differ by about $0.024$ at $z=2$.
Unlike the pointwise posterior median curves, the dash-dotted lines in  Fig.\ \ref{fig5}  are reconstructed  $w_{\rm DE}$-s with the posterior-median value of each parameter: $\Omega_{\rm DM}=0.2950$, $H_0=68.73$~km/s/Mpc, $\alpha=3.06\times10^{-3}$, and $\eta_{\rm in}=5.26\times10^{-3}$ (Fig.\ \ref{fig10}), and  $\Omega_{\rm DM}=0.2948$, $H_0=68.72$~km/s/Mpc,
$\alpha=2.93\times10^{-3}$, 
$\eta_{\rm in}=4.48\times10^{-3}$, and $\lambda=0.525$ (Fig.\ \ref{figP6c}). 
The MAP parameters are $\Omega_{\rm DM}=0.2975$, $H_0=68.86$~km/s/Mpc, $\alpha=2.04\times10^{-4}$, and $\eta_{\rm in}=1.09\times10^{-3}$ (Fig.\ \ref{fig10}), and $\Omega_{\rm DM}=0.2976$, $H_0=68.86$~km/s/Mpc,
 $\alpha=1.12\times10^{-3}$, $\eta_{\rm in}=1.06\times10^{-3}$, and $\lambda=0.239$ (Fig.\ \ref{figP6c}).
The MCMC prior ranges are given in Table \ref{tabPriors}.

Both potentials have maxima at $\vartheta=0$, while the width of \eqref{eq0033} is controlled by the free parameter $\lambda$; 
for $\lambda\to0$ it reduces to the constant potential. Near the maximum $\tilde V\simeq\tilde V_0(1-\lambda^2\vartheta^2)$, so that $V_0/\cosh\vartheta$ matches $V_0/\cosh^2(\lambda\vartheta)$ with $\lambda=1/\sqrt2$ only to quadratic order around $\vartheta=0$. Since $\vartheta_{\rm in}=0$, the field sits at the maximum today and, up to $z=2.5$, moves only slightly away from it ($|\vartheta|<0.17$ for $95\%$ of the posterior samples of both potentials), so the shape of the potential enters mainly through its curvature at the maximum, $-V_{,\vartheta\vartheta}(0)/V_0=2\lambda^2$. The MCMC analysis uses $0.1\leq\lambda\leq10$ (Table \ref{tabPriors}).

	\begin{figure}[h!]
		\centering
		\includegraphics[width=0.95\textwidth]{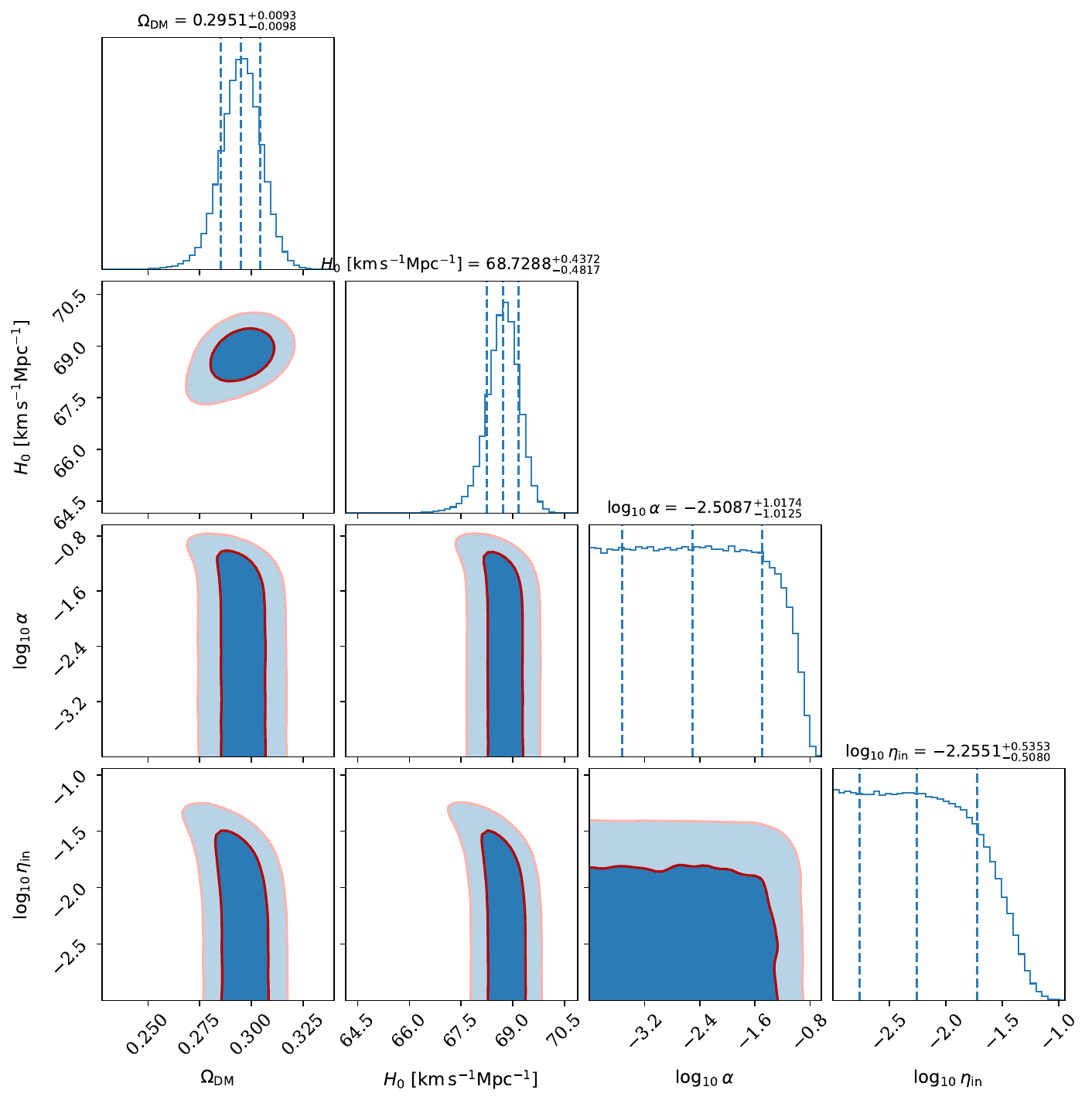}
		\caption{\footnotesize Corner plot for $V=V_0$ for four free parameters and $2.05\times10^6$ post-burn-in samples. The prior ranges are as in Table \ref{tabPriors}. }
		\label{fig13}
	\end{figure}

	\begin{figure}[h!]
		\centering
		\includegraphics[width=0.95\textwidth]{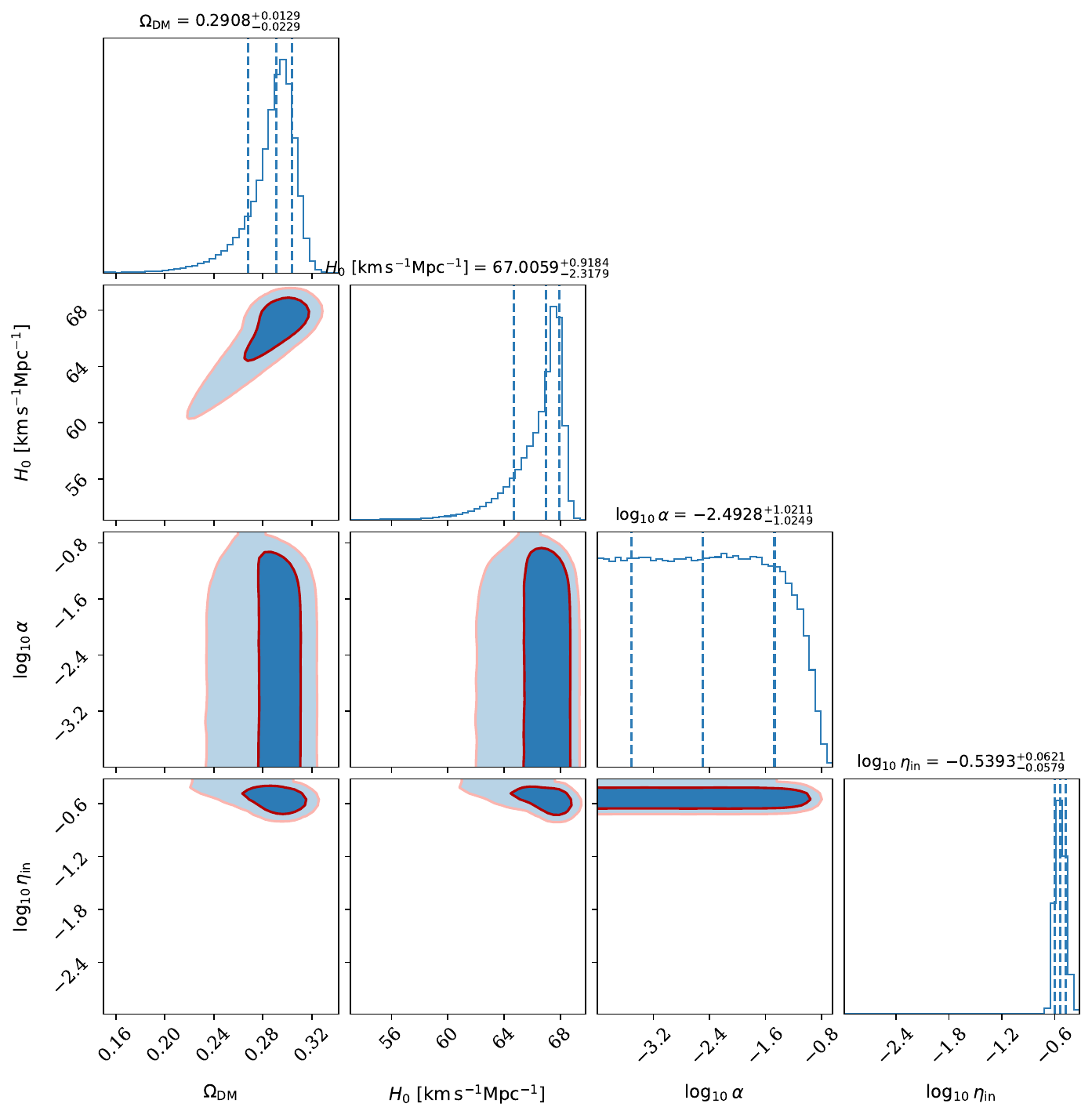}
		\caption{\footnotesize Corner plot for $V=V_0e^{-\vartheta}$ for four free parameters and $2.05\times10^6$ post-burn-in samples.}
		\label{fig11}
	\end{figure}

	\begin{figure}[h!]
		\centering
		\includegraphics[width=0.8\textwidth]{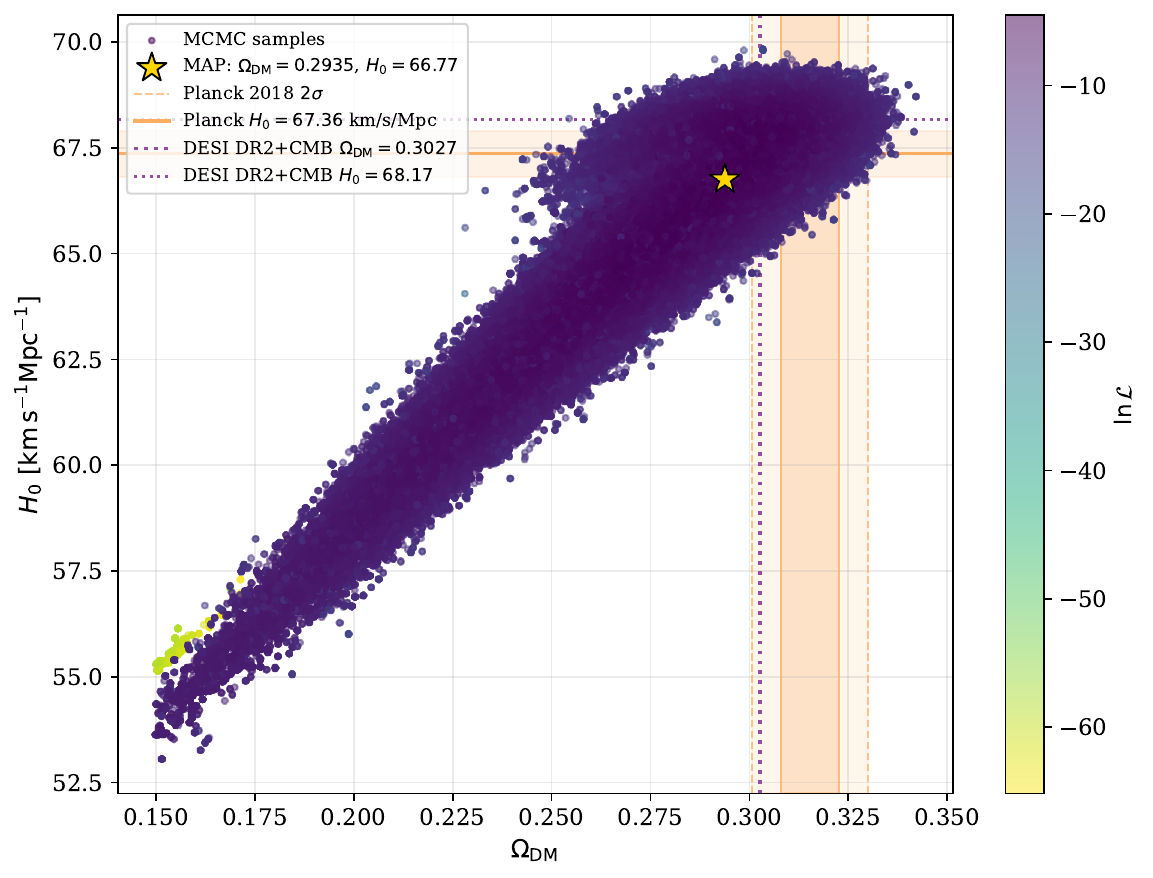}
		\caption{\footnotesize Posterior samples for $V=V_0e^{-\vartheta}$, in the $\Omega_{\rm DM}$--$H_0$ plane, colored by log-likelihood $\ln\mathcal L$. The yellow star marks the MAP sample ($\Omega_{\rm DM}=0.2935$, $H_0=66.77$ km/s/Mpc). Also shown are the Planck 2018 \cite{planck2018} (in orange: $H_0=67.36$ km/s/Mpc (horizontal solid line), and $\Omega_{\rm DM}=0.315$ with $1\sigma$ and $2\sigma$ bands) and DESI DR2 BAO+CMB \cite{desi} ($\Omega_{\rm DM}=0.3027$ and  $H_0=68.17$ km/s/Mpc (dotted lines)) reference values. The posterior extends along the $\Omega_{\rm DM}$--$H_0$ degeneracy toward low values, down to the lower prior boundary $\Omega_{\rm DM}=0.15$, but only $0.8\%$ of the samples have $\Omega_{\rm DM}<0.20$ and $1.5\%$ have $H_0<60$~km/s/Mpc. $39\%$ of the samples lie above the Planck value of $H_0$ and $8\%$ above the DESI+CMB value.}
		\label{fig12}
	\end{figure}

	\begin{figure}[h!]
		\centering
		\includegraphics[width=0.9\textwidth]{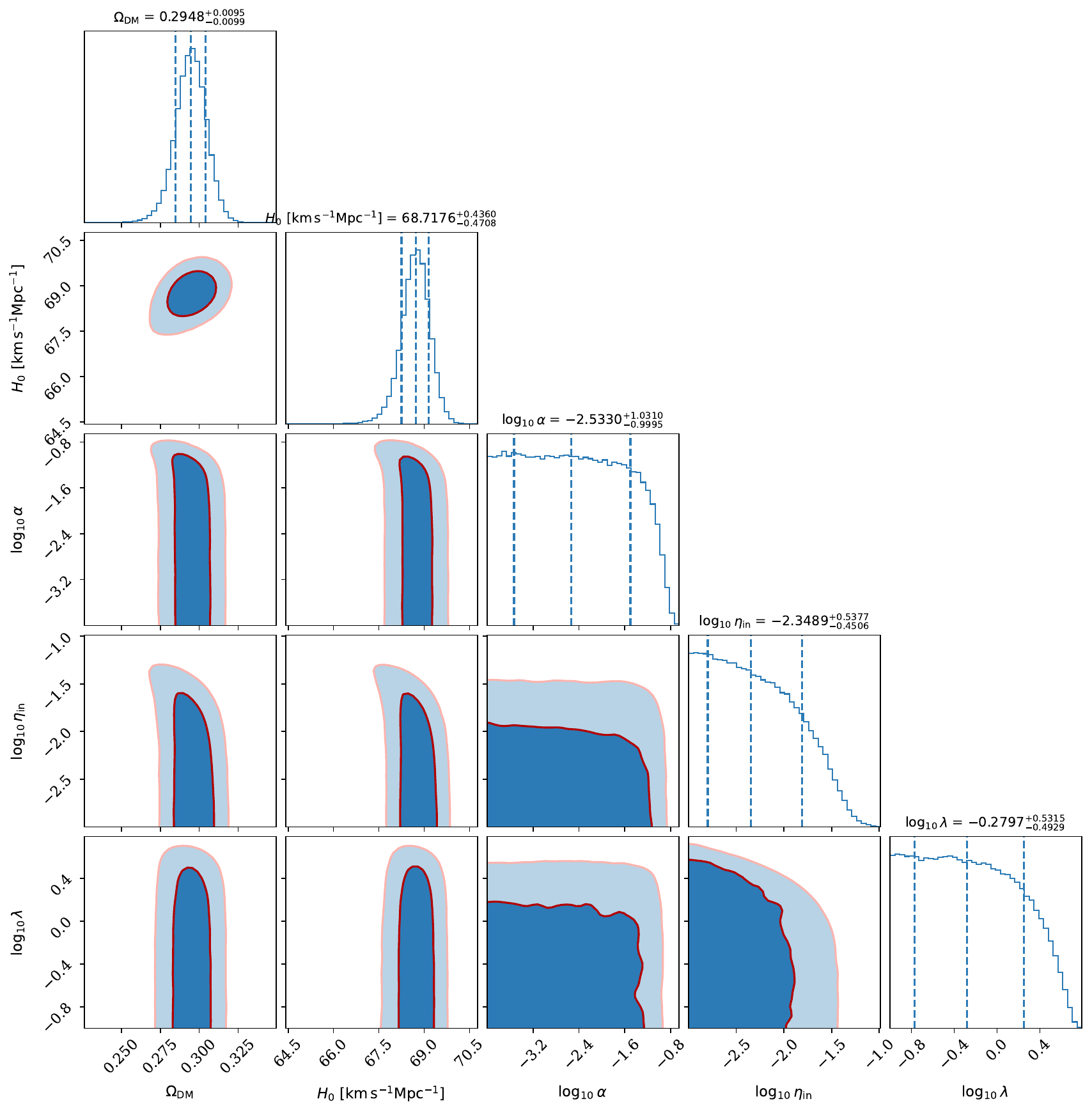}
		\caption{\footnotesize Corner plot for $V=V_0/\cosh^2(\lambda\vartheta)$ for five free parameters and $2.05\times10^6$ post-burn-in samples. }
		\label{figP6corner}
	\end{figure}

	\begin{figure}[h!]
		\centering
		\includegraphics[width=0.9\textwidth]{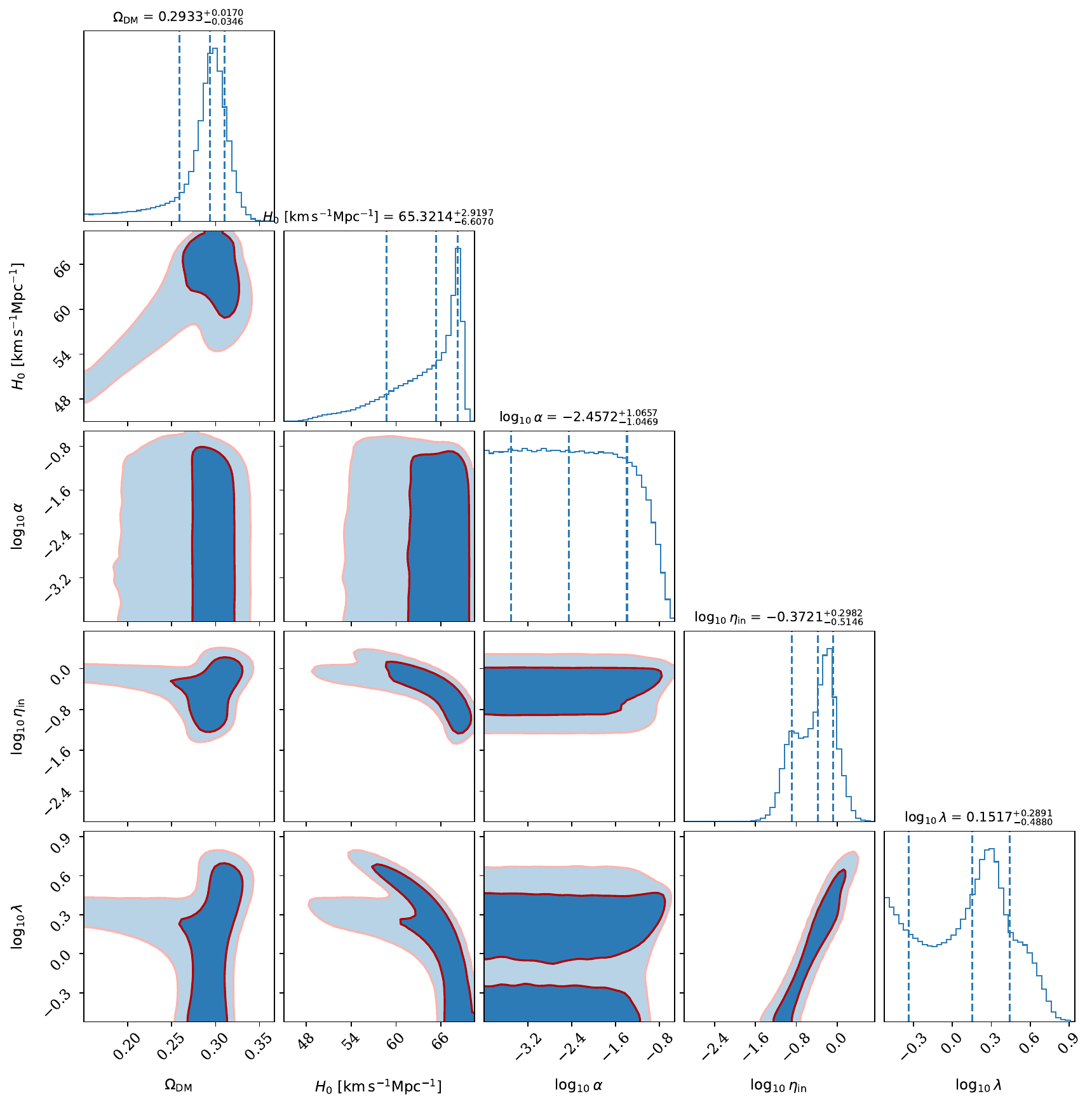}
		\caption{\footnotesize Corner plot for $V=V_0e^{-\lambda\vartheta}$ for five free parameters, $50\,000$ steps, and $1.02\times10^7$ post-burn-in samples. }
		\label{figP1corner}
	\end{figure}

	\section{Statistical (MCMC) analysis}
	\label{sec:mcmc}
	We constrain the five potentials $V=V_0$, $V_0e^{-\vartheta}$, $V_0e^{-\lambda\vartheta}$, $V_0/\cosh\vartheta$ and $V_0/\cosh^2(\lambda\vartheta)$ with the DESI DR2 BAO data \cite{desi}. The free parameters are $\Omega_{\rm DM}$, $H_0$, $\log_{10}\alpha$, $\log_{10}\eta_{\rm in}$,  and $\log_{10}\lambda$ (for the two potentials that depend on $\lambda$), with uniform priors in the ranges of Table \ref{tabPriors}. We fix $\vartheta_{\rm in}=0$ and $\Omega_k=0$, and the amplitude $V_0\equiv V_{\rm in}$  is evaluated using Eq.\ (\ref{eq1010}).

	Parameters with the same meaning in all models share the same prior, so that the bounds on $\alpha$ can be compared between potentials.  For $V_0e^{-\lambda\vartheta}$, the lower bound $\lambda=0.3$ corresponds to $1+w_{\rm DE}\geq0.01$ today for the instantaneous balance of slope and Hubble friction, $\eta_*=\lambda/\sqrt{9-\lambda^2}$ (vanishing right-hand side of Eq.\ (\ref{eq004}) at $a=1$), whereas $\lambda\to0$ is the constant potential. For $V_0/\cosh^2(\lambda\vartheta)$ the range of $\lambda$ corresponds to curvatures of the maximum, $- V_{,\vartheta\vartheta}(0)/V_0=2\lambda^2$, between $0.02$ and $200$. Where the data give only an upper bound, the $95\%$ limit depends on the lower edge of the log-uniform prior.
	\begin{table}[h!]
		\centering
		\small\caption{\footnotesize Uniform (flat) prior ranges used in the MCMC analysis. The initial field value is fixed at
 $\vartheta_{\rm in}=0$ for all potentials; $\log_{10}\lambda$ is a free parameter only for the two potentials containing $\lambda$ (see text).}
		\begin{tabular}{lccccc}
			\hline
			Potential & $\Omega_{\rm DM}$ & $H_0$ [km/s/Mpc] & $\log_{10}\alpha$ & $\log_{10}\eta_{\rm in}$ & $\log_{10}\lambda$ \\
			\hline
			$V=V_0, V_0e^{-\vartheta},V_0/\cosh\vartheta$ & $[0.15,\,0.45]$ & $[45,\,80]$ & $[-4.0,\,-0.5]$ & $[-3.0,\,1.0]$ & / \\
			$V=V_0e^{-\lambda\vartheta}$ & $[0.15,\,0.45]$ & $[45,\,80]$ & $[-4.0,\,-0.5]$ & $[-3.0,\,1.0]$ & $[-0.52,\,1.0]$ \\
			$V=V_0/\cosh^2(\lambda\vartheta)$ & $[0.15,\,0.45]$ & $[45,\,80]$ & $[-4.0,\,-0.5]$ & $[-3.0,\,1.0]$ & $[-1.0,\,1.0]$ \\
			\hline
		\end{tabular}
		\\[2pt]
	
		\label{tabPriors}
	\end{table}
	The BAO data are the ratios $D_M/r_d$ and $D_H/r_d$ at six effective redshifts and $D_V/r_d$ at $z_{\rm eff}=0.295$, $13$ measurements in total \cite{desi}. For $\Omega_k=0$, the distances $D_H(z)=c/(H_0h(z))$, $D_M(z)=(c/H_0)\int_0^z dz'/h(z')$ and $D_V=(zD_HD_M^2)^{1/3}$ \cite{hogg1999} are obtained in parallel with the integration of Eqs.\ (\ref{eq003})--(\ref{eq0004}), and the likelihood is $\mathcal{L}\propto e^{-\chi^2/2}$ with
	\begin{equation}
		\chi^2=\Delta\vec d^{\,\top}\,C^{-1}\,\Delta\vec d,
		\qquad
		\Delta\vec d=\vec d_{\rm th}-\vec d_{\rm obs},
		\label{eqChi2}
	\end{equation}
	where $\vec d$ is the vector of the $13$ measured ratios, $\vec d_{\rm th}$ its model prediction, and $C$ the DESI covariance matrix, which correlates only $D_M/r_d$ and $D_H/r_d$ at the same $z_{\rm eff}$ \cite{desi}. The sound horizon is computed from the fitting formula \cite{aizpuru2021}
	\begin{equation}
		r_d=\frac{45.5337\,\ln(7.20376/\omega_m)}{\sqrt{1+9.98592\,\omega_b^{\,0.801347}}}\ \ {\rm Mpc},
		\qquad \omega_m\equiv\Omega_{\rm DM} h^2,\ \ \omega_b\equiv\Omega_b h^2,\ \ h\equiv H_0/(100\ {\rm km\,s^{-1}\,Mpc^{-1}}),
		\label{eqRd}
	\end{equation}
	with $\Omega_b h^2=0.02237$ held fixed \cite{planck2018}. The formula is calibrated for $\omega_m\in[0.13,0.15]$. The posterior median is $\omega_m\simeq0.139$ for the $\Lambda$CDM-like potentials, but $0.131$ for $V_0e^{-\vartheta}$ and $0.126$ for $V_0e^{-\lambda\vartheta}$, for which $47\%$ and $60\%$ of the posterior, respectively, lie below the calibrated range. The derived $H_0$ and $r_d$ thus rely on this early-Universe calibration rather than on the BAO data alone.

	We sample the posterior with the affine-invariant ensemble sampler \texttt{emcee} \cite{emcee,goodmanweare}, with $256$ walkers and $10\,000$ steps ($50\,000$ for $V_0e^{-\lambda\vartheta}$), discarding the first $2000$ ($10\,000$) steps as burn-in. Samples for which the integration fails before $z=2.5$, e.g., because the argument of the square root in Eq.\ (\ref{eq0007}) becomes negative, are rejected. The across-walker Gelman--Rubin statistic \cite{gelmanrubin,emceeautocorr} is $\hat R<1.008$ for $V_0$, $V_0/\cosh\vartheta$ and $V_0/\cosh^2(\lambda\vartheta)$ and $\hat R<1.03$ for $V_0e^{-\vartheta}$, and the integrated autocorrelation time $\tau_{\rm int}$ \cite{goodmanweare} gives more than $10^4$ independent samples for each parameter. For $V_0e^{-\lambda\vartheta}$ the mixing is slower ($\tau_{\rm int}\approx300$--$1050$ steps, $\hat R\leq1.016$), but the medians in the four quarters of the chain agree within $0.1\sigma$.

	Table \ref{tabMCMC} lists the posterior medians with $68\%$ credible intervals. The bands in the posterior plots of $H(z)$ and $w_{\rm DE}(z)$ in Figs.\  \ref{fig4}, \ref{fig0}, \ref{fig2}, \ref{fig9}, and \ref{fig5} are the pointwise $1\sigma$ and $2\sigma$ intervals (16th--84th and 2.5th--97.5th percentiles) of $300$ random post-burn-in samples.
	\begin{table}[h!]
		\centering
		\small\caption{\footnotesize Posterior medians with $68\%$ credible intervals for the five potentials (prior ranges as in Table \ref{tabPriors}). $^\ddagger$Only an upper bound is obtained; the lower end of the quoted interval is set by the prior. $^\dagger$The posterior does not vanish at the lower prior bound ($\lambda=0.3$, and $\Omega_{\rm DM}=0.15$ along the $\Omega_{\rm DM}$--$H_0$ degeneracy), so the lower end of the interval depends on the prior. The DESI \cite{desi} and Planck \cite{planck2018} reference values are $\Omega_{\rm DM}\approx0.296$--$0.315$ and $H_0\approx67.4$--$68.4$ km/s/Mpc.}
		\begin{tabular}{lccccc}
			\hline
			Potential & $\Omega_{\rm DM}$ & $H_0$ [km/s/Mpc] & $\log_{10}\alpha$ & $\log_{10}\eta_{\rm in}$ & $\log_{10}\lambda$ \\
			\hline
			$V=V_0$ & $0.295^{+0.009}_{-0.010}$ & $68.73^{+0.44}_{-0.48}$ & $-2.51^{+1.02}_{-1.01}\,{}^\ddagger$ & $-2.26^{+0.54}_{-0.51}\,{}^\ddagger$ & / \\
			$V=V_0e^{-\vartheta}$ & $0.291^{+0.013}_{-0.023}$ & $67.01^{+0.92}_{-2.32}$ & $-2.49^{+1.02}_{-1.02}\,{}^\ddagger$ & $-0.539^{+0.062}_{-0.058}$ & / \\
			$V=V_0e^{-\lambda\vartheta}$ & $0.293^{+0.017}_{-0.035}\,{}^\dagger$ & $65.3^{+2.9}_{-6.6}\,{}^\dagger$ & $-2.46^{+1.07}_{-1.05}\,{}^\ddagger$ & $-0.37^{+0.30}_{-0.51}$ & $0.15^{+0.29}_{-0.49}\,{}^\dagger$ \\
			$V=V_0/\cosh\vartheta$ & $0.295^{+0.009}_{-0.010}$ & $68.73^{+0.44}_{-0.48}$ & $-2.51^{+1.02}_{-1.01}\,{}^\ddagger$ & $-2.28^{+0.52}_{-0.49}\,{}^\ddagger$ & / \\
			$V=V_0/\cosh^2(\lambda\vartheta)$ & $0.295^{+0.009}_{-0.010}$ & $68.72^{+0.44}_{-0.47}$ & $-2.53^{+1.03}_{-1.00}\,{}^\ddagger$ & $-2.35^{+0.54}_{-0.45}\,{}^\ddagger$ & $-0.28^{+0.53}_{-0.49}\,{}^\ddagger$ \\
			\hline
		\end{tabular}
		\label{tabMCMC}
		\\[2pt]
	\end{table}
	The MAP point of each chain, i.e., its post-burn-in sample with the highest posterior, is given in Table \ref{tabMAP} and used for the MAP curves in Figs.\ \ref{figOk0} and \ref{figOk3}, and for the $\alpha=0$ curves in Figs.\ \ref{fig4}, \ref{fig7}, \ref{figP1c} and \ref{fig5}. It agrees with the medians within $1\sigma$ for the well-constrained parameters, but does not represent the posterior for the weakly constrained ones ($\alpha$, $\lambda$, and $\eta_{\rm in}$, except for $V_0e^{-\vartheta}$). For $V_0e^{-\lambda\vartheta}$, the MAP point ($\lambda=3.60$, $\eta_{\rm in}=1.06$, $H_0=60.65$~km/s/Mpc) lies at the large-$\lambda$ end of the posterior ridge, where $\chi^2$ is lowest, whereas the medians ($\lambda=1.42$, $\eta_{\rm in}=0.42$, $H_0=65.3$~km/s/Mpc) lie at smaller $\lambda$, where the posterior volume is larger.
	\begin{table}[h!]
		\centering
		\small\caption{\footnotesize Maximum-a-posteriori (MAP) parameters for the five potentials, same chains as Table \ref{tabMCMC}. $\vartheta_{\rm in}=0$ for all potentials. $\chi^2$ is evaluated at the MAP point; dof $=13-n_{\rm par}$, with $n_{\rm par}=4$ for $V=V_0$, $V_0e^{-\vartheta}$ and $V_0/\cosh\vartheta$, and $n_{\rm par}=5$ for the two potentials with a free $\lambda$.}
		\begin{tabular}{lcccccc}
			\hline
			Potential & $\Omega_{\rm DM}$ & $H_0$ [km/s/Mpc] & $\alpha$ & $\eta_{\rm in}$ & $\lambda$ & $\chi^2$ (dof) \\
			\hline
			$V=V_0$ & $0.2975$ & $68.86$ & $1.02\times10^{-3}$ & $1.13\times10^{-3}$ & / & $10.28$ (9) \\
			$V=V_0e^{-\vartheta}$ & $0.2935$ & $66.77$ & $1.82\times10^{-4}$ & $0.298$ & / & $8.99$ (9) \\
			$V=V_0e^{-\lambda\vartheta}$ & $0.3143$ & $60.65$ & $1.08\times10^{-4}$ & $1.06$ & $3.60$ & $5.61$ (8) \\
			$V=V_0/\cosh\vartheta$ & $0.2975$ & $68.86$ & $2.04\times10^{-4}$ & $1.09\times10^{-3}$ & / & $10.28$ (9) \\
			$V=V_0/\cosh^2(\lambda\vartheta)$ & $0.2976$ & $68.86$ & $1.12\times10^{-3}$ & $1.06\times10^{-3}$ & $0.239$ & $10.28$ (8) \\
			\hline
		\end{tabular}
		\label{tabMAP}
		\\[2pt]
	\end{table}
	The lowest $\chi^2$ at the MAP point is obtained for $V_0e^{-\lambda\vartheta}$, $\chi^2=5.61$ (dof$=8$), followed by $V_0e^{-\vartheta}$, $\chi^2=8.99$ (dof$=9$). The other three potentials give $\chi^2\simeq10.28$, practically the $\Lambda$CDM value $\chi^2=10.27$ (dof$=11$) obtained with the same likelihood. All models, including $\Lambda$CDM, thus fit the DESI DR2 BAO data acceptably ($\chi^2/{\rm dof}\lesssim1.3$).

The corner plot for $V=V_0$ (Fig.\ \ref{fig13}) shows that the posteriors of $\alpha$ and $\eta_{\rm in}$ are flat up to $\alpha\approx0.03$
and $\eta_{\rm in}\approx 0.018$. To wit, the DESI BAO \cite{desi} data alone do not bound $\alpha$ and $\eta_{\rm in}$  from below, and give only upper bounds: $\alpha<0.076$ (95\%) and  $\eta_{\rm in}<0.033$ (95\%). The remaining two parameters  $\Omega_{\rm DM}=0.295^{+0.009}_{-0.010}$ and $H_0=68.73^{+0.44}_{-0.48}$~km/s/Mpc are well constrained, with $\chi^2=10.28$ (dof$=9$) at the MAP point.

	We examine the exponential-potential ($V=V_0e^{-\vartheta}$) chain in more detail below, since this is the simplest potential, without an additional shape parameter, for which the data select a nonvanishing field velocity today $\eta_{\rm in}$.
Figure \ref{fig11} shows its corner plot: the one- and two-dimensional marginalized posteriors for all four free parameters. 
The parameter $\eta_{\rm in}$ is sharply constrained, $\eta_{\rm in}=0.289^{+0.044}_{-0.036}$,
 well within the prior interval and anticorrelated with $\Omega_{\rm DM}$ and $H_0$, while $\log_{10}\alpha$ remains flat up to 
$\alpha\approx0.03$ and is suppressed above it. The $\Omega_{\rm DM}$ and $H_0$ posteriors are skewed toward low values, $\Omega_{\rm DM}=0.291^{+0.013}_{-0.023}$ and $H_0=67.01^{+0.92}_{-2.32}$~km/s/Mpc, and positively correlated with each other. 
 Figure \ref{fig12} shows the same chain projected onto the $\Omega_{\rm DM}$--$H_0$ plane, with each sample colored by its log-likelihood and overlaid with the Planck 2018 \cite{planck2018} and DESI DR2 \cite{desi} reference values. 

Fig. \ref{figP6corner} shows the corner plot for $V=V_0/\cosh^2(\lambda\vartheta)$ for all five free parameters.
The posterior for $\Omega_{\rm DM}$ and $H_0$  is unimodal and practically identical to that for $V=V_0$, while it is flat for $\alpha<0.075$ and $\eta_{\rm in}<0.028$ (95\%). The width parameter is bounded only from above, $\lambda<3.0$ (95\%). For larger $\lambda$, the potential maximum is so narrow that even a small initial field velocity $\eta_{\rm in}$ leads, integrating backwards, to rapid growth of the field velocity and large deviations from $w_{\rm DE}=-1$ at $z\gtrsim1$. This bound is degenerate with $\eta_{\rm in}$: $\lambda>3$ is allowed only for $\eta_{\rm in}\lesssim10^{-2}$, so a one-dimensional bound on $\lambda$ depends on the lower prior bound on $\eta_{\rm in}$.
The corner plot for  $V=V_0/\cosh\vartheta$ is not presented since it is very similar to that for $V=V_0$ and shows the same
 characteristics as $V=V_0/\cosh^2(\lambda\vartheta)$ plot.

A substantially different feature appears in the corner plot for $V=V_0e^{-\lambda\vartheta}$ in Fig.\ \ref{figP1corner}.
The posterior lies on a narrow ridge in the $(\lambda,\eta_{\rm in})$ plane, along which $\eta_{\rm in}$ grows and $H_0$ decreases with 
$\lambda$. For $\lambda<1$ ($38\%$ of the samples) $\eta_{\rm in}\simeq0.14$ and $H_0=68.1^{+0.6}_{-1.1}$~km/s/Mpc, whereas for
 $\lambda>1$ $\eta_{\rm in}\simeq0.6$, $H_0=62^{+4}_{-6}$~km/s/Mpc, and the MAP point lies at $\lambda=3.60$. The posterior density at the lower prior bound $\lambda=0.3$ is $70\%$ of its maximum, so the lower end of the $\lambda$ interval is set by the prior, and the upper bound on the holographic parameter, $\alpha<0.10$ (95\%), is somewhat weaker than for the other potentials.

	Taken together, these figures show which parameters the BAO data actually pin down for each potential and which are left essentially free. For $V=V_0$, $V_0/\cosh\vartheta$ and $V_0/\cosh^2(\lambda\vartheta)$, only the matter density $\Omega_{\rm DM}$ and the expansion rate $H_0$ come out well determined and broadly consistent with the DESI DR2 BAO+CMB values \cite{desi}, whereas $H_0$ lies above and $\Omega_{\rm DM}$ about $1.7\sigma$ below the Planck 2018 values \cite{planck2018}. 
The holographic parameter $\alpha$ and the field velocity $\eta_{\rm in}$ are constrained only from above: the data are equally happy with $\alpha=0$ or $\eta_{\rm in}=0$, i.e.\ with standard cosmology. 
Hence, with these potentials the tachyon model behaves, in practice, just like $\Lambda$CDM.
For $V=V_0e^{-\vartheta}$, the fixed slope of the potential forces $\eta_{\rm in}$ away from zero, so this is the one case where the field velocity is pinned to a definite nonzero value rather than merely bounded.
The holographic parameter $\alpha$ for this potential remains unconstrained as before. For $V=V_0e^{-\lambda\vartheta}$, where the slope $\lambda$ is itself free, the corner plot shows not an isolated best-fit point but an extended ridge along which $\lambda$, $\eta_{\rm in}$ and $H_0$ vary together: a steeper potential goes with a larger field velocity today, $\eta_{\rm in}\simeq0.3\lambda$, i.e., a larger $1+w_{\rm DE}(0)$, which the BAO data compensate by a lower $H_0$.


\section{Discussion}
\label{discussion}
We have shown how the modification of FRW cosmology, motivated by the holographic braneworld scenario, affects dynamical DE
in several tachyon DE models. We investigated late-time acceleration in the holographic braneworld cosmology with non-vanishing spatial curvature and tachyon DE in addition to cold DM.
We have analyzed a set of typical tachyon potentials, including the simplest one--a constant--that generates the Chaplygin gas equation of state. 

 For the sake of being as general as possible, we have assumed 
	the FRW  metric with nonvanishing spatial curvature quantified by the curvature density parameter $\Omega_k$.
However, as shown in Figs.\ \ref{figOk0} and \ref{figOk3},
the effect of nonvanishing $\Omega_k$ on the effective DE is practically negligible in models with MAP values of $\alpha$.
For that reason, we have not included $\Omega_k$ as a free parameter in our MCMC analysis.

	We have performed numerical calculations of signatures of possible observable deviations from the standard $\Lambda$CDM late-time cosmology for five typical tachyon DE models. We have confronted our model with the BAO measurements from the second data release (DR2) of DESI. The posterior distributions of the model parameters  $\Omega_{\rm DM}$, $H_0$, the holographic parameter $\alpha$, the initial value of the tachyon field velocity $\eta_{\rm in}$, and the shape parameter $\lambda$
 are sampled with the MCMC method, using a variant of the Metropolis--Hastings algorithm. From the samples, we have obtained the marginalized posterior medians with their credible intervals, the posterior bands of $H(z)$ and $w_{\rm DE}(z)$, and the MAP point, i.e., the parameter values with the highest posterior probability, which for the flat priors used here coincide with the minimum $\chi^2$ fit. The MAP values are used for the illustrative solutions in Sec.\ \ref{sec:potentials}, whereas Sec.\ \ref{sec:mcmc} presents the full statistical analysis.

A few universal features characterize our potentials.
First, the effective  DE equation of state $w_{\rm DE}$
	 in holographic cosmology for all five potentials
 is always greater than $-1$, just as in the standard cosmology.
To wit, the holographic braneworld cosmology modification does not support late-time phantom crossing of DE
suggested quite broadly in recent literature and motivated by the CPL parameterization.
 Second, for all five potentials, the posterior is unimodal for $\Omega_{\rm DM}$ and $H_0$ and practically flat for the other parameters, except for $\eta_{\rm in}$, which peaks for the exponential potentials.
Third, except for the exponential potentials $V=V_0e^{-\vartheta}$ and $V_0e^{-\lambda\vartheta}$, the effective $w_{\rm DE}$ monotonically increases with $z$ starting from today's value close to $-1$.

The potentials differ by a few salient attributes.
For $V=V_0/\cosh\vartheta$, the posterior  for $\Omega_{\rm DM}=0.295^{+0.009}_{-0.010}$, $H_0=68.73^{+0.44}_{-0.48}$~km/s/Mpc are peaked while  $\eta_{\rm in}<0.030$ (95\%) and $\alpha<0.076$ (95\%) are flat and  bounded only from above. The posterior is practically identical to that for $V=V_0$ (Fig.\ \ref{fig13}), because for $\vartheta_{\rm in}=0$ and small $\eta_{\rm in}$ the field remains close to the maximum of the potential, where $V\simeq V_0$. Similarly, for $V=V_0/\cosh^2(\lambda\vartheta)$, the posteriors for $\Omega_{\rm DM} $ and $H_0$ are peaked and practically identical to that for $V=V_0$ while the parameters  $\eta_{\rm in}<0.028$ (95\%),  $\alpha<0.075$, and the width $\lambda<3.0$ (95\%)  are roughly flat and are bounded from above.

For the exponential potentials, $w_{\rm DE}$ decreases from today's value near $-0.9$ to a minimum at $z\approx0.5$--$1$ and then increases monotonically. Remarkably, this behavior does not contradict the predictions of the scalar-field-thawing quintessence model of
Dinda, Maartens, and Saito \cite{dinda}.

For $V=V_0e^{-\vartheta}$, $\eta_{\rm in}=0.289^{+0.044}_{-0.036}$ is sharply constrained, well within the prior interval, and anticorrelated with $\Omega_{\rm DM}$ and $H_0$. The parameter $\alpha$ remains flat up to $\alpha\approx0.03$ and is suppressed above it. The $\Omega_{\rm DM}$ and $H_0$ posteriors are skewed toward low values, $\Omega_{\rm DM}=0.291^{+0.013}_{-0.023}$ and $H_0=67.01^{+0.92}_{-2.32}$~km/s/Mpc, and positively correlated with each other (see Figs.\ \ref{fig11} and \ref{fig12}).

For $V=V_0e^{-\lambda\vartheta}$, the posterior lies on a narrow ridge in the $(\lambda,\eta_{\rm in})$ plane, along which $\eta_{\rm in}$ grows and $H_0$ decreases with $\lambda$.
The samples of this model stretch away from the reference values toward lower $H_0$ and lower $\Omega_{\rm DM}$, tracing out the $\Omega_{\rm DM}$--$H_0$--$\lambda$ degeneracy. BAO distances alone cannot tell apart a standard expansion history from one in which a more strongly evolving dark-energy component compensates a slower Hubble rate, and breaking this degeneracy would require additional data such as the CMB or Type Ia supernovae.

\section*{Acknowledgments}

This work has been supported by the ICTP-SEENET-MTP project NT-03 in 2025 and the COST Action CA23130 "Bridging high and low energies in search of quantum gravity (BridgeQG)". The work of G.S.Dj., D.D.D., and M.M. was supported by the Ministry of Science, Technological Development and Innovation of the Republic of Serbia under contract no.\ 451-03-34/2026-03/200124, while the work of M.S.\ was supported by contract no.\ 451-03-34/2026-03/200113. G.S.Dj. acknowledges the support of the CEEPUS projects RS-1514-05-2425 and M-RS-1514-2526, and the CERN-TH department, thanking the latter also for its kind hospitality and numerous useful consultations on the subject.



\begin{thebibliography}{99}

		\bibitem{perl1}
		S.~Perlmutter \textit{et al.} [Supernova Cosmology Project],
		Astrophys. J. \textbf{517}, 565-586 (1999)
		[arXiv:astro-ph/9812133 [astro-ph]].
		\bibitem{ries1}
		A.~G.~Riess \textit{et al.} [Supernova Search Team],
		Astron. J. \textbf{116}, 1009-1038 (1998)
		[arXiv:astro-ph/9805201 [astro-ph]];
		A.~G.~Riess \textit{et al.} [Supernova Search Team],
		Astrophys. J. \textbf{560}, 49-71 (2001)
		[arXiv:astro-ph/0104455 [astro-ph]].

		\bibitem{wett2}
		C.~Wetterich,
		Nucl. Phys. B \textbf{302}, 668-696 (1988)
		[arXiv:1711.03844 [hep-th]];
		P.~J.~E.~Peebles and B.~Ratra,
		Astrophys. J. Lett. \textbf{325}, L17 (1988);
		R.~R.~Caldwell, R.~Dave and P.~J.~Steinhardt,
		Phys. Rev. Lett. \textbf{80}, 1582-1585 (1998)
		[arXiv:astro-ph/9708069 [astro-ph]];
		I.~Zlatev, L.~M.~Wang and P.~J.~Steinhardt,
		Phys. Rev. Lett. \textbf{82}, 896-899 (1999)
		[arXiv:astro-ph/9807002 [astro-ph]].
		\bibitem{arme3}
		C.~Armendariz-Picon, T.~Damour and V.~F.~Mukhanov,
		Phys. Lett. B \textbf{458}, 209-218 (1999)
		[arXiv:hep-th/9904075 [hep-th]].
		\bibitem{peeb4}
		P.~J.~E.~Peebles and B.~Ratra,
		Rev. Mod. Phys. \textbf{75}, 559-606 (2003)
		[arXiv:astro-ph/0207347 [astro-ph]];
		T.~Padmanabhan,
		Phys. Rept. \textbf{380}, 235-320 (2003)
		[arXiv:hep-th/0212290 [hep-th]].


		\bibitem{desi}
		M.~Abdul Karim \textit{et al.} [DESI],
		Phys. Rev. D \textbf{112}, no.8, 083515 (2025)
		[arXiv:2503.14738 [astro-ph.CO]].

		\bibitem{Wu:2025wyk}
		P.~J.~Wu,
		``Comparison of dark energy models using late-universe observations,''
		Phys. Rev. D \textbf{112}, no.4, 043527 (2025)
		[arXiv:2504.09054 [astro-ph.CO]].

		\bibitem{Wolf:2025jed}
		W.~J.~Wolf, C.~Garc{\'\i}a-Garc{\'\i}a, T.~Anton and P.~G.~Ferreira,
		``Assessing cosmological evidence for non-minimal coupling,''
		Phys. Rev. Lett. \textbf{135}, no.8, 081001 (2025)
		[arXiv:2504.07679 [astro-ph.CO]].

		\bibitem{arkani}
		N.~Arkani-Hamed, S.~Dimopoulos and G.~R.~Dvali,
		Phys. Lett. B \textbf{429}, 263-272 (1998)
		[arXiv:hep-ph/9803315 [hep-ph]];
		I.~Antoniadis, N.~Arkani-Hamed, S.~Dimopoulos and G.~R.~Dvali,
		Phys. Lett. B \textbf{436}, 257-263 (1998)
		[arXiv:hep-ph/9804398 [hep-ph]];
		L.~Randall and R.~Sundrum,
		Phys. Rev. Lett. \textbf{83}, 4690-4693 (1999)
		[arXiv:hep-th/9906064 [hep-th]].
		R.~Maartens and K.~Koyama,
		Living Rev.\ Rel.\  {\bf 13}, 5 (2010)
		[arXiv:1004.3962 [hep-th]].


		\bibitem{apostolopoulos}
		P.~S.~Apostolopoulos, G.~Siopsis and N.~Tetradis,
			{\em Cosmology from an AdS Schwarzschild black hole via holography},
		Phys.\ Rev.\ Lett.\  {\bf 102}, 151301 (2009)
		[arXiv:0809.3505 [hep-th]].
%
		\bibitem{bilic1}
		N.~Bili\'c,
			{\em Randall-Sundrum versus holographic cosmology},
		Phys.\ Rev.\ D {\bf 93}, no. 6, 066010 (2016)
		[arXiv:1511.07323 [gr-qc]].
%
		\bibitem{bertini1}
		N.~R.~Bertini, N.~Bilic and D.~C.~Rodrigues,
		Phys. Rev. D \textbf{102}, no.12, 123505 (2020)
		[arXiv:2007.02332 [gr-qc]].

		\bibitem{long}
		J.~C.~Long, H.~W.~Chan, A.~B.~Churnside, E.~A.~Gulbis, M.~C.~M.~Varney and J.~C.~Price,
		Nature \textbf{421}, 922-925 (2003)
		[arXiv:hep-ph/0210004 [hep-ph]].

		\bibitem{gao}
		C.~Gao,
		Phys.\ Rev.\ D {\bf 86}, 103512 (2012)
		[arXiv:1208.2790 [gr-qc]].

		\bibitem{bertini2}
		N.~R.~Bertini, N.~Bilic and D.~C.~Rodrigues,
		Phys. Rev. D \textbf{105}, no.2, 023509 (2022)
		[arXiv:2012.05154 [gr-qc]].
		
						\bibitem{mishra}
		S.~S.~Mishra, W.~L.~Matthewson, V.~Sahni, A.~Shafieloo and Y.~Shtanov,
		JCAP \textbf{11}, 018 (2025)
		[arXiv:2507.07193 [astro-ph.CO]].
		
		\bibitem{dvali}
		G.~R.~Dvali, G.~Gabadadze and M.~Porrati,
		Phys. Lett. B \textbf{485}, 208-214 (2000)
		[arXiv:hep-th/0005016 [hep-th]].

		\bibitem{bilicJCAP}
		N.~Bilic, D.~D.~Dimitrijevic, G.~S.~Djordjevic, M.~Milosevic and M.~Stojanovic,
		\emph{JCAP} \textbf{08} (2019) 034
		[arXiv:1809.07216].
		
				\bibitem{buchert}
		T.~Buchert and M.~Carfora,
		Class. Quant. Grav. \textbf{25}, 195001 (2008)
		[arXiv:0803.1401 [gr-qc]].

		\bibitem{divalentino}
		E.~Di Valentino, A.~Melchiorri and J.~Silk,
		Nature Astron. \textbf{4}, no.2, 196-203 (2019)
		[arXiv:1911.02087 [astro-ph.CO]].


		\bibitem{chudaykin}
		A.~Chudaykin, K.~Dolgikh and M.~M.~Ivanov,
		Phys. Rev. D \textbf{103}, no.2, 023507 (2021)
		[arXiv:2009.10106 [astro-ph.CO]].

		\bibitem{handley}
		W.~Handley,
		Phys. Rev. D \textbf{103}, no.4, L041301 (2021)
		[arXiv:1908.09139 [astro-ph.CO]].

		\bibitem{burwig}
		N.~L.~Burwig and D.~A.~Easson,
		Phys. Rev. D \textbf{113}, no.8, 083530 (2026)
		[arXiv:2510.13971 [hep-th]].
		

		\bibitem{khlopov}
		M.~Khlopov, M.~Krasnov and J.~Nov{\'a}k,
		[arXiv:2608.16935 [gr-qc]].
		
						\bibitem{bilic4}
		N.~Bilic, G.~B.~Tupper and R.~D.~Viollier,
		J. Phys. A \textbf{40}, 6877-6882 (2007)
		doi:10.1088/1751-8113/40/25/S33
		[arXiv:gr-qc/0610104 [gr-qc]].
		
				\bibitem{bilic5}
		N.~Bilic, G.~B.~Tupper and R.~D.~Viollier,
		Phys. Rev. D \textbf{80}, 023515 (2009)
		doi:10.1103/PhysRevD.80.023515
		[arXiv:0809.0375 [gr-qc]].
		
		
				\bibitem{bagla}
		J.~S.~Bagla, H.~K.~Jassal and T.~Padmanabhan,
		Phys. Rev. D \textbf{67}, 063504 (2003)
		[arXiv:astro-ph/0212198 [astro-ph]].
%
		\bibitem{singh1}
		A.~Singh, A.~Sangwan and H.~K.~Jassal,
		JCAP \textbf{04}, 047 (2019)
		[arXiv:1811.07513 [gr-qc]].
%
		\bibitem{singh2}
		R.~Singh, A.~C.~Neelakandan and H.~K.~Jassal,
		Eur. Phys. J. C \textbf{86}, no.5, 455 (2026)
		[arXiv:2512.09744 [astro-ph.CO]].

%

		\bibitem{gibbons}
		G.~W.~Gibbons,
		Class. Quant. Grav. \textbf{20}, S321-S346 (2003)
		[arXiv:hep-th/0301117 [hep-th]].
%
%
		\bibitem{sen}
		A.~Sen,
		JHEP \textbf{10}, 008 (1999)
		[arXiv:hep-th/9909062 [hep-th]].
		
				\bibitem{gorini}
		V.~Gorini, A.~Kamenshchik, U.~Moschella and V.~Pasquier,
		doi:10.1142/9789812704030{\_}0050
		[arXiv:gr-qc/0403062 [gr-qc]].
%
\bibitem{chevallier}
M.~Chevallier and D.~Polarski,
Int. J. Mod. Phys. D \textbf{10}, 213-224 (2001)
[arXiv:gr-qc/0009008 [gr-qc]].
%
\bibitem{linder}
E.~V.~Linder,
Phys. Rev. Lett. \textbf{90}, 091301 (2003)
doi:10.1103/PhysRevLett.90.091301
[arXiv:astro-ph/0208512 [astro-ph]].

\bibitem{dinda}
B.~R.~Dinda, R.~Maartens and S.~Saito,
[arXiv:2605.13546 [astro-ph.CO]].
%
\bibitem{dinda2}
S.~L.~Guedezounme, B.~R.~Dinda and R.~Maartens,
JCAP \textbf{01}, 062 (2026)
[arXiv:2507.18274 [astro-ph.CO]].
%
\bibitem{giare}
W.~Giar{\`e} and J.~Sakstein,
[arXiv:2610.37836 [astro-ph.CO]].
%
		\bibitem{feroz}
		F.~Feroz, M.~P.~Hobson and M.~Bridges,
		Mon. Not. Roy. Astron. Soc. \textbf{398}, 1601-1614 (2009)
		[arXiv:0809.3437 [astro-ph]].
		
		\bibitem{padilla}
		L.~E.~Padilla, L.~O.~Tellez, L.~A.~Escamilla and J.~A.~Vazquez,
		Universe \textbf{7}, no.7, 213 (2021)
		[arXiv:1903.11127 [astro-ph.CO]].
		
		
		\bibitem{emcee}
		D.~Foreman-Mackey, D.~W.~Hogg, D.~Lang and J.~Goodman,
		Publ. Astron. Soc. Pac. \textbf{125}, 306-312 (2013)
		doi: 10.1086/670067
		[arXiv:1202.3665 [astro-ph.IM]].
		
		\bibitem{goodmanweare}
		J.~Goodman and J.~Weare,
		``Ensemble samplers with affine invariance,''
		Commun. Appl. Math. Comput. Sci. \textbf{5}, no.1, 65-80 (2010).
		
				\bibitem{brown}
		J.~D.~Brown and K.~V.~Kuchar,
		Phys. Rev. D \textbf{51}, 5600-5629 (1995)
		[arXiv:gr-qc/9409001 [gr-qc]].
%
%
		\bibitem{lim}
		E.~A.~Lim, I.~Sawicki and A.~Vikman,
		``Dust of Dark Energy,''
		JCAP \textbf{05}, 012 (2010)
		[arXiv:1003.5751 [astro-ph.CO]].
%
		\bibitem{Bilic:2013dda}
		N.~Bili\'c and G.~B.~Tupper,
		\emph{AdS braneworld with backreaction},
		\emph{Central Eur.\ J.\ Phys.} \textbf{12} (2014) 147
		[arXiv:1309.6588].
%
		\bibitem{babichev}
		E.~Babichev and S.~Ramazanov,
		``Caustic free completion of pressureless perfect fluid and k-essence,''
		JHEP \textbf{08}, 040 (2017)
		[arXiv:1704.03367 [hep-th]].
		\bibitem{bilic}
		N.~Bilic, G.~B.~Tupper and R.~D.~Viollier,
		Phys. Lett. B \textbf{535}, 17-21 (2002)
		[arXiv:astro-ph/0111325 [astro-ph]].

			\bibitem{kamenshchik}
		A.~Y.~Kamenshchik, U.~Moschella and V.~Pasquier,
		Phys. Lett. B \textbf{511}, 265-268 (2001)
		[arXiv:gr-qc/0103004 [gr-qc]].


		\bibitem{fabris}
		J.~C.~Fabris, S.~V.~B.~Goncalves and P.~E.~de Souza,
		Gen. Rel. Grav. \textbf{34}, 53-63 (2002)
		[arXiv:gr-qc/0103083 [gr-qc]];
		Gen. Rel. Grav. \textbf{34}, 2111-2126 (2002)
		[arXiv:astro-ph/0203441 [astro-ph]].


		\bibitem{bento}
		M.~C.~Bento, O.~Bertolami and A.~A.~Sen,
		Phys. Rev. D \textbf{66}, 043507 (2002)
		doi:10.1103/PhysRevD.66.043507
		[arXiv:gr-qc/0202064 [gr-qc]].
		
						\bibitem{carturan}
		D.~Carturan and F.~Finelli,
		Phys. Rev. D \textbf{68}, 103501 (2003)
		doi:10.1103/PhysRevD.68.103501
		[arXiv:astro-ph/0211626 [astro-ph]].
%
				\bibitem{multamaki}
		T.~Multamaki, M.~Manera and E.~Gaztanaga,
		Phys. Rev. D \textbf{69}, 023004 (2004)
		[arXiv:astro-ph/0307533 [astro-ph]].

		
				\bibitem{sandvik}
		H.~Sandvik, M.~Tegmark, M.~Zaldarriaga and I.~Waga,
		Phys. Rev. D \textbf{69}, 123524 (2004)
		doi:10.1103/PhysRevD.69.123524
		[arXiv:astro-ph/0212114 [astro-ph]].

		
		
		\bibitem{hogg1999}
		D.~W.~Hogg,
		``Distance measures in cosmology,''
		[arXiv:astro-ph/9905116 [astro-ph]].
		
				\bibitem{aizpuru2021}
		A.~Aizpuru, R.~Arjona and S.~Nesseris,
		Phys. Rev. D \textbf{104}, no.4, 043521 (2021)
		[arXiv:2106.00428 [astro-ph.CO]].
		
				\bibitem{planck2018}
		N.~Aghanim \textit{et al.} [Planck],
		Astron. Astrophys. \textbf{641}, A6 (2020)
		[arXiv:1807.06209 [astro-ph.CO]].
		
		
		
				\bibitem{gelmanrubin}
		A.~Gelman and D.~B.~Rubin,
		``Inference from Iterative Simulation Using Multiple Sequences,''
		Statist. Sci. \textbf{7}, no.4, 457-472 (1992).

			\bibitem{emceeautocorr}
		\texttt{emcee} documentation, ``Autocorrelation analysis \& convergence,''
		https://emcee.readthedocs.io/en/stable/tutorials/autocorr/.
		
		
		

%

%
		\bibitem{bilic3}
		N.~Bili\'c, S.~Domazet and G.~S.~Djordjevic,
			{\em Particle creation and reheating in a braneworld inflationary scenario},
		Phys.\ Rev.\ D {\bf 96}, no. 8, 083518 (2017)
		[arXiv:1707.06023 [hep-th]]
%
		\bibitem{Pasqua:2026uzf}
		A.~Pasqua,
		``Scalar Field Reconstructions of Standard, Power Law and Logarithmic Holographic Dark Energy with a Gauss-Bonnet IR cut-off,''
		[arXiv:2605.18934 [gr-qc]].
%
	\end{thebibliography}
\end{document}